\documentclass[aps,pre,twocolumn,superscriptaddress,nofootinbib,floatfix,10pt]{revtex4-2}
\usepackage{graphicx}
\usepackage{amsmath,amssymb}
\usepackage{xcolor}
\newcommand{\htop}{h_{\rm top}}
\graphicspath{{figures/}{../figures/}}
\usepackage[colorlinks=true,linkcolor=blue,citecolor=blue,urlcolor=blue]{hyperref}

\begin{document}

\title{How a quantum repeller is built}

\author{Leonardo Ermann}
\author{Gabriel G. Carlo}
\affiliation{DFTIFSC, GIyA, Comisi\'on Nacional de Energ\'ia At\'omica (CNEA) and CONICET, Buenos Aires, Argentina\\
ECyT, Universidad Nacional de General San Mart\'in (UNSAM), B1653HIM San Mart\'in, Argentina}

\date{\today}

\begin{abstract}
Open chaotic quantum systems with a projective opening, the simplest models of chaotic scattering, decay through
resonances that are organized by the classical repeller. We follow how these resonances change along quantum routes
to chaos in the open baker map, where an opening of decreasing size takes the repeller from a single periodic orbit to
a fat chaotic set. We study how the long-lived resonances are built from the short periodic orbits and whether they
keep their identity. On a generic route the single orbit undergoes a transition to a chaotic repeller when a cascade of
orbits that loop around it enters the system. The quantum threshold is as sharp as the quantum resolution allows, and
the long-lived spectrum reorganizes where the classical repeller changes. The quantum multiplet associated with
the orbit is not lost at the transition: it transforms into two of the longest-lived resonances of the new chaotic set. Along the
route the identity of the short orbits is diluted gradually, and at the fat end a long-lived resonance is shared by
two to three times fewer orbits than an eigenstate of the closed map. An exceptional route, in which the repeller
passes through two orbits joined in one direction, bridges the two ends of the route and combines their minimal
elements in a single stage. There, and just above the thresholds of both routes, the resonances of single orbits, used as seeds of scar functions, represent the multiplets better than Gaussian tubes. This generalized seed incorporates the thin end of the routes into a global semiclassical
description of how a quantum repeller is built, and it allows us to follow single orbits through some of the
transitions.
\end{abstract}

\maketitle

\section{Introduction}

An open quantum system decays through resonances, the complex eigenvalues of its non-unitary evolution. When the
classical dynamics is chaotic, the long-lived resonances are organized by the repeller, the set of trajectories that
never escape \cite{Altmann2013,DyatlovZworski2019}. Open quantum maps are the simplest models of this situation
\cite{NSZ2011,Novaes2013,Pedrosa2009,Ermann2026csr}. We consider the projective opening, in which everything that
enters the hole is lost, the standard model of chaotic scattering. For this opening the number of long-lived resonances
follows a fractal Weyl law
\cite{LinZworski2002,LuSridharZworski2003,SchomerusTworzydlo2004,NonnenmacherZworski2007,Shepelyansky2008}, their right
and left eigenstates concentrate on the unstable and stable manifolds of the repeller
\cite{KNPS2006,NonnenmacherRubin2007}, and in smooth systems their decay is bounded in terms of the classical
topological pressure \cite{NonnenmacherZworski2009,DyatlovJin2017}. These results tell us how many long-lived
resonances there are and how fast they can decay, but this does not tell us how each resonance is put together from
the classical structures of the repeller.

A constructive answer is offered by the short periodic orbit approach. In closed systems, scar functions are built on
the shortest periodic orbits and propagated for times of the order of the Ehrenfest time, the time in which the dynamics spreads a minimal wave
packet over the system, and the matrix elements between scar functions of different orbits come from the heteroclinic intersections of their manifolds
\cite{Heller1984,Vergini2000,VerginiCarlo2000,VerginiCarlo2001,CarloVerginiLustemberg2002,VerginiSchneiderRivas2008,Wisniacki2005,Wisniacki2006,ErmannSaraceno2008}.
Longer orbits need not be included, because they appear as heteroclinic circuits in the matrix elements between short
ones. Novaes \textit{et al.} carried the approach over to open maps \cite{Novaes2009}, and a few short orbits were enough
to reproduce the long-lived resonances of the open baker map, with a number of orbits that follows the fractal Weyl law
\cite{Pedrosa2012}. Scarring survives the opening \cite{WisniackiCarlo2008,ErmannCarloSaraceno2009}, and for openings of
the order of $\hbar$ the classical transients must be added to the repeller \cite{Ermann2012transient,Carlo2013transients}.
In an open system most heteroclinic circuits leave through the opening. One may therefore expect that the short orbits
keep their identity better than in a closed system, so that each long-lived resonance belongs to one orbit, or to a few.
Whether this is so has remained an open question \cite{WisniackiCarlo2008}.

The main objective here is to characterize the quantum route to chaos in an open system: how the long-lived resonances
and their eigenstates change, stage by stage, as the repeller goes from a single periodic orbit to a chaotic set, and
what this tells us about the question above. We take the open baker map with a window of width $w$ centered at $q_c$
\cite{Pedrosa2009,ErmannLetter2026,ErmannP3},
the region of phase space that is not lost, and widen the window at fixed center. For most centers the route is short:
the repeller is a single orbit, and at a threshold it becomes a chaotic set in which every periodic orbit is connected
with every other one. We call such a route generic and follow it in detail. For a few centers the route passes through
intermediate stages, two orbits joined in one direction and a chaotic set that does not yet contain one of the old
orbits. In these exceptional routes a single stage combines the minimal elements of the two ends; we analyse one case in detail. The center of the map, $q_c=1/2$, is a very singular case that can be regarded as an extreme limit of the exceptional route: there the cascade of orbits joined in one direction never stops, and all its orbits have zero entropy \cite{ErmannP3}.

What should we expect? A heuristic count, which we make precise in Sec.~\ref{sec:model}, suggests where the orbits could
lose their identity. Between two short orbits of a chaotic repeller there are about $e^{\htop t}$ heteroclinic circuits
of length $t$, where $\htop$ is the topological entropy, and each circuit carries a quantum amplitude of order
$e^{-\lambda_Lt/2}$, with $\lambda_L$ the Lyapunov exponent. The total weight of the circuits of length $t$ then behaves
as $e^{(\htop-\lambda_L/2)t}$. When $\htop<\lambda_L/2$ the long circuits die out and the orbits should keep their
identity; when $\htop>\lambda_L/2$ they proliferate and the orbits should mix. The quantity $\htop-\lambda_L/2$ is the
topological pressure at $\beta=1/2$, a property of the classical repeller, computed from its periodic orbits alone,
whose relevance is quantum: for smooth maps it bounds the decay of all resonances \cite{NonnenmacherZworski2009}. Its
sign is the standard distinction between thin and thick trapped sets in open systems; we call the repeller thin when it
is negative and fat when it is positive. Of course, the count ignores the phases of the circuits, so it is only a guide,
and we will see that the identity of the orbits changes gradually rather than at the sign change.

We find that the generic route has three qualitatively different stages. In the first, the repeller is a single orbit, and its multiplet, the set of resonances that the orbit generates, is the whole semiclassical content of the spectrum. The second begins at a threshold that we can write explicitly, when a cascade of orbits that loop around the single orbit enters the window and the entropy appears; the quantum spectrum follows this classical change without anticipating it. The multiplet of the orbit is not lost at the threshold: it becomes two of the longest-lived resonances of the young chaotic set, the chaotic repeller just above the threshold, in which a long-lived resonance is shared by one to three orbits. In the third, for larger entropy, the identity of the short orbits is diluted gradually but not lost, and a long-lived resonance is shared by a number of orbits that grows as the exponential of the entropy times the Ehrenfest time. The exceptional route shows a different behavior,
which has to be included for the analysis to be complete, and it shows how the minimal elements of the generic case
interact: as long as the pieces of the repeller are joined in one direction, the open map is nearly triangular in their
basis and each piece keeps its own resonances. This is where the resonant states of single orbits become useful: used as seeds of scar functions in place of Gaussian tubes, they describe the multiplets better, and they do so also just above the threshold of either route. With this generalized seed the thin end of the routes enters the global analysis, and we can follow single orbits through some of the transitions.

The paper is organized as follows. Section~\ref{sec:model} introduces the model and the tools. Section~\ref{sec:one}
describes a single orbit, Sec.~\ref{sec:typical} the generic route, and Sec.~\ref{sec:rare} the exceptional route. Section~\ref{sec:fat} analyses the fat end of the route and the identity of the orbits, and Sec.~\ref{sec:conc} summarizes.

\section{Model and tools}\label{sec:model}

The baker map acts on the unit torus as
\begin{equation}
(q,p)\mapsto\bigl(2q-b,\,(p+b)/2\bigr),\qquad b=\lfloor 2q\rfloor\in\{0,1\}.
\label{eq:baker}
\end{equation}
Each step doubles the position $q$ and halves the momentum $p$, and the first binary digit $b$ of $q$ moves from $q$
to $p$. Lines of constant $p$ are therefore stretched (they are the unstable manifolds) and lines of constant $q$ are
contracted (the stable manifolds), with the same Lyapunov exponent $\lambda_L=\ln2$ everywhere. We open the map with a
position window $W$, a closed arc of width $w$ centered at $q_c$. A trajectory escapes as soon as its $q$ leaves $W$, and
the repeller is the set of points whose trajectory stays in $W$ for all past and future times. The points that stay in
$W$ for all future times, whatever their past, form the forward-trapped set; in position they lie on the stable
manifolds of the repeller, and they form the survivor set of the doubling map with a hole
\cite{GlendinningSidorov2015,ErmannP3}. The topological entropy $\htop$ of the repeller is the growth rate of the number of its
periodic orbits: there are about $e^{\htop T}$ of them with period up to $T$.

The topological pressure weights these orbits with their instability. Its precise definition and the reasons for the
value $\beta=1/2$ are given in Appendix~\ref{app:pressure}. Here it is enough to say that, since all orbits of the
baker map expand by the same factor $2$ per step, the pressure is $P(\beta)=\htop-\beta\lambda_L$. The value
$\beta=1$ describes classical probabilities: $P(1)=\htop-\lambda_L$ is minus the escape rate $\gamma$, the rate at which
the measure of the trajectories that have not escaped decays. The value $\beta=1/2$ describes quantum amplitudes,
whose squares are the classical probabilities, so that an amplitude that survives $t$ steps near an orbit is of order
$e^{-\lambda_Lt/2}$ rather than $e^{-\lambda_Lt}$. This is why $P(1/2)=\htop-\lambda_L/2$ controls the sum over circuits
of the introduction, and why we call the repeller thin when $P(1/2)<0$ and fat when $P(1/2)>0$.

Quantum mechanically, the Hilbert space has dimension $N$, and the positions $q_l=(l+1/2)/N$, $l=0,\dots,N-1$, form
the lattice on which the states are written; each lattice site stands for a cell of width $1/N$, the quantum
resolution in position. The usual quantization of the baker map \cite{BalazsVoros1989,Saraceno1990,SaracenoVoros1994,ErmannSaracenoScholarpedia} is
\begin{equation}
U=G_N^\dagger\,(G_{N/2}\oplus G_{N/2}),
\label{eq:U}
\end{equation}
where $(G_N)_{jk}=N^{-1/2}e^{-2\pi i(j+1/2)(k+1/2)/N}$ is a discrete Fourier transform on $N$ sites and $G_{N/2}$ the same
on $N/2$ sites. The operator $U$ takes each half of the position lattice to momentum with $N/2$ points and back to
position with $N$ points, which doubles $q$ and halves $p$ as in Eq.~(\ref{eq:baker}). We call it the Fourier
quantization. The opened map keeps the $M={\rm round}(wN)$ consecutive sites of the window, the first of which is
${\rm round}(q_cN)-\lfloor M/2\rfloor$, and its nonzero spectrum is that of the $M\times M$ block $H=\Pi_WU\Pi_W$, with
$\Pi_W$ the projector on the window. The resonances are the eigenvalues $\lambda$ of $H$, with right and left
eigenvectors $H|\psi^R\rangle=\lambda|\psi^R\rangle$ and $\langle\psi^L|H=\lambda\langle\psi^L|$. After one step a
resonant state keeps the fraction $|\lambda|^2$ of its norm. We call long-lived the resonances with $|\lambda|>0.6$. Widening the window at fixed center adds one site at a time, alternately at the left and at the right edge; we call
lattice window the set of $M$ sites of $W$ at a given $N$, and widening step the addition of one site, so that
consecutive lattice windows differ by exactly one site.

The matrix elements of $U$ have the closed form
\begin{equation}
U_{lj}=\frac{c_l\,\phi_b(l)}{\sin[\pi(q_l-2q_j+b)]},\qquad |c_l|=\frac1N,
\label{eq:kernel}
\end{equation}
where $b=\lfloor 2q_j\rfloor\in\{0,1\}$ is the branch of $q_j$ ($b=0$ for $j<N/2$ and $b=1$ for $j\ge N/2$), $c_l=-[1+i(-1)^l]/(\sqrt2\,iN)$, $\phi_0=1$ and $\phi_1=i(-1)^l$. The amplitude sent
from site $j$ to site $l$ is large when $q_l$ is close to the classical image $2q_j-b$, but it does not vanish away from
it: it decays only as $1/(N\times\text{distance})$. We call this slowly decaying part of $U_{lj}$, away from the classical
image, the tail of the kernel. It is the quantum spreading of a classical point, and wherever a state is cut sharply,
at the edges of the window or at the discontinuity of the map at $q=1/2$, the tails produce diffraction. The tails can
be removed: the Walsh quantization of the baker map \cite{ErmannSaraceno2006,KNNS2008} sends each site only to the two
sites of its classical image, and we use it below as a reference without diffraction. The Fourier quantization of Eq.~(\ref{eq:U}) belongs to a broad family of quantizations of the baker map which, as shown in Ref.~\cite{ErmannSaraceno2006}, can all be written as a common simple map, the essential baker map, perturbed by diffraction; the Walsh quantization is its dyadic case.

Since $H$ is not normal, the right and left eigenvectors of a resonance are different vectors. We measure how
different with the Petermann factor \cite{Petermann1979,ChalkerMehlig1998,TrefethenEmbree2005}
\begin{equation}
K=\frac{\|\psi^L\|^2\,\|\psi^R\|^2}{|\langle\psi^L|\psi^R\rangle|^2}\ge1,
\label{eq:kappa}
\end{equation}
which equals one when the two vectors are parallel, as for a normal operator, and grows as they become orthogonal. It
measures the sensitivity of the resonance to perturbations. If the open map is changed by a small $\delta H$, the
resonance moves to first order by $\delta\lambda=\langle\psi^L|\delta H|\psi^R\rangle/\langle\psi^L|\psi^R\rangle$, so that
$|\delta\lambda|\le K^{1/2}\|\delta H\|$: a resonance with $K\gg1$ can move much more than the size of the perturbation.

\paragraph{Scar functions and seeds.} We use the scar functions of Ref.~\cite{Novaes2009}. For every periodic orbit of
period $T$ with points $(q_j,p_j)$ we take coherent states centered at the points. The tube functions $|\phi_k\rangle$
are the $T$ combinations of them that diagonalize the map restricted to these states (we call them Gaussian tubes), which rotates each one by the
phase $e^{i\theta_k}$ of its eigenvalue. These are an example of seeds of the scar functions. A generic seed may have different right and left
vectors, $|\xi^R_k\rangle$ and $|\xi^L_k\rangle$, whose eigenvalue has the phase $e^{i\theta_k}$; for the Gaussian tubes, which
are normal, $|\xi^R_k\rangle=|\xi^L_k\rangle=|\phi_k\rangle$. The right and left scar functions are
\begin{subequations}
\begin{align}
|\Psi_k^R\rangle&\propto\sum_{t=0}^{\tau}H^t\,e^{-it\theta_k}\cos\Bigl(\frac{\pi t}{2\tau}\Bigr)|\xi^R_k\rangle,\\
|\Psi_k^L\rangle&\propto\sum_{t=0}^{\tau}(H^\dagger)^t\,e^{it\theta_k}\cos\Bigl(\frac{\pi t}{2\tau}\Bigr)|\xi^L_k\rangle.
\end{align}
\label{eq:scar}
\end{subequations}
Each term propagates the seed $t$ steps with the open map, forward with $H$ for the right functions and backward with
$H^\dagger$ for the left ones, so that they spread along the unstable and the stable manifold respectively, as the
resonant states do. The phase $e^{-it\theta_k}$ undoes the rotation of the seed, so that the terms add coherently, and the
cosine switches the propagation off smoothly at the evolution time $\tau={\rm round}(\log_2N)$. This is twice the
Ehrenfest time $t_E=\frac12\log_2N$, the number of steps in which the map stretches a coherent state, of width
$\sigma=(2\pi N)^{-1/2}$, to the size of the torus. A scar function is thus a local object, built with the dynamics near
the orbit up to a time of the order of the Ehrenfest time. The vector on which the sum acts, here the tube $|\phi_k\rangle$, is the seed of the
scar function, and in Sec.~\ref{sec:one} we introduce other seeds. We call $D$ the number of scar functions, the
dimension of the basis. With the scar functions in the columns of matrices $\Psi^R$ and $\Psi^L$, the approximate
resonances solve the generalized eigenvalue problem
\begin{equation}
Sv=\lambda Ov,\qquad S=\Psi^{L\dagger}H\Psi^R,\qquad O=\Psi^{L\dagger}\Psi^R,
\label{eq:gep}
\end{equation}
where $S$ is the scar matrix and $O$ the overlap matrix of this nonorthogonal basis. We call its eigenvalues $\mu_k$ the
semiclassical eigenvalues, and we measure how well they reproduce a resonance $\lambda_j$ by the spectral error
\begin{equation}
\varepsilon_j=\min_k|\lambda_j-\mu_k|,
\label{eq:error}
\end{equation}
the distance from the exact resonance to the closest semiclassical eigenvalue.

\paragraph{Identity of an orbit.} To ask whether a resonance belongs to one orbit we use its weight on the scar
functions of each orbit. Let $\psi$ be a normalized right eigenvector, $Q_{\mathcal O}$ the orthogonal projector on the space spanned by the right
scar functions of the orbit $\mathcal O$, and $Q$ the orthogonal projector on the space spanned by
the right scar functions of all the orbits in the basis. We define
\begin{equation}
\begin{aligned}
\omega_{\mathcal O}&=\|Q_{\mathcal O}\psi\|^2,\qquad F=\|Q\psi\|^2,\\
I&=\max_{\mathcal O}\omega_{\mathcal O},\qquad n_{\rm eff}=\frac FI .
\end{aligned}
\label{eq:identity}
\end{equation}
$F$ is the part of the resonance that the basis captures, $I$ the part carried by the best single orbit, and $I/F$ the
share of the captured part that belongs to that orbit. If the resonance belongs to one orbit, $I=F$ and $n_{\rm eff}=1$;
if it is spread evenly over $n$ orbits whose spaces do not overlap, $I=F/n$ and $n_{\rm eff}=n$. We therefore call
$n_{\rm eff}$ the effective number of orbits of the resonance.

The spaces of different orbits overlap, and this overlap alone gives $n_{\rm eff}$ a value larger than one even for a
state that has nothing to do with the orbits. To know what value to compare with, we build a reference. We take an
orthonormal basis of the space spanned by all the right scar functions, form random vectors in it with independent
complex Gaussian coefficients, so that they are spread uniformly over that space without favouring any orbit, and
compute $n_{\rm eff}$ for them with Eq.~(\ref{eq:identity}), taking the median over 300 vectors. A resonance whose
$n_{\rm eff}$ is well below this reference is concentrated on fewer orbits than a state of the same space chosen
without regard to the orbits.

\paragraph{Spectral rearrangement.} To quantify how much the spectrum changes along a route we compare consecutive
lattice windows. For each long-lived resonance $\lambda_j(w)$ of a window we take its distance $\delta_j$ to the nearest
resonance of the previous window and its distance $s_j$ to the nearest other long-lived resonance of the same window,
and we define the rearrangement
\begin{equation}
R(w)=\frac{\#\{j:\ \delta_j>s_j/2\}}{\#\{j\}},
\label{eq:rearrangement}
\end{equation}
the fraction of long-lived resonances that move by more than half the local spacing when the window grows by one site.
It is zero for a spectrum that only drifts and one for a spectrum that is completely reorganized.

\section{A single orbit}\label{sec:one}

\begin{figure}
\includegraphics[width=0.9\columnwidth]{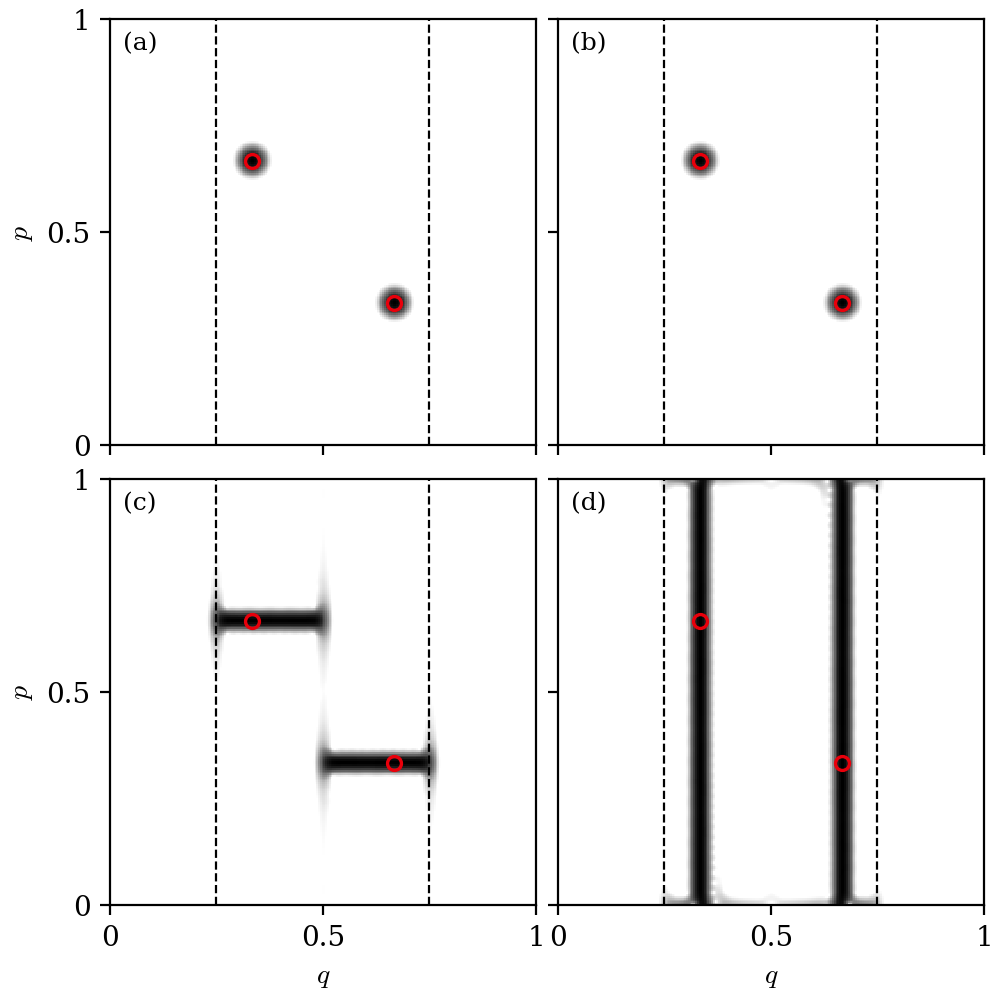}
\caption{Husimi densities (log scale, three decades) for the 2-orbit $A$ (circles) of the window $w=1/2$, $q_c=1/2$
(dashed lines), $N=1000$. (a), (b) Right and left Gaussian tube; (c), (d) right and left single-orbit states.}
\label{fig:husimi}
\end{figure}

All the routes start here. For $w=1/2$ a single periodic orbit survives for almost every center $q_c$
\cite{ErmannLetter2026,BullettSentenac1994}, and its $T$ long-lived resonances form the multiplet
\begin{equation}
\lambda_k=2^{-1/2}\exp\Bigl[\frac{i(\Phi+2\pi k)}{T}\Bigr],\qquad \Phi=\pi N\sum_tb_tp_t,
\label{eq:multiplet}
\end{equation}
with $k=0,\dots,T-1$, $b_t$ the branch of the $t$-th point of the orbit and $p_t$ its momentum \cite{ErmannLetter2026}.
Each piece of this formula has a classical meaning. The modulus $2^{-1/2}=e^{-\lambda_L/2}$ is the square root of the
classical survival per step near a hyperbolic orbit, since at every step half of a small neighborhood is stretched out
of it. The phase $\Phi$ is fixed by the action of the orbit \cite{ErmannLetter2026}, and the $T$ members differ by $T$-th
roots of unity because the orbit returns after $T$ steps. The exact resonances differ from Eq.~(\ref{eq:multiplet}) by
finite-$N$ corrections of order $10^{-2}$. We call single-orbit states the right and left eigenvectors of the multiplet
computed with an open map in which the orbit is the only one that survives, as if nothing else existed; here the orbit
is alone, and they are exact. Throughout we use as example the 2-orbit $A=\{1/3,2/3\}$, with binary word $01$, which is
the single orbit of the window $q_c=1/2$, $w=1/2$, and of the generic routes of Sec.~\ref{sec:typical}.

\paragraph{What else is in the spectrum?} The multiplet is not the whole spectrum of the open map. In the window
$w=1/2$ with $A$ alone we find, at $N=500$, $1000$ and $2000$, the doublet with modulus $2^{-1/2}$, one or two resonances with modulus between $0.45$ and $0.6$, and a band of $13$, $17$
and $18$ resonances with modulus between $0.3$ and $0.45$, followed by many of smaller modulus. The Walsh quantization of the same window, which has no tails, has exactly two nonzero eigenvalues at
$N=512$, $1024$ and $2048$: the doublet, with modulus $2^{-1/2}$. Everything below the multiplet in the Fourier
quantization therefore comes from the tails, that is, from diffraction at the sharp cuts, and none of it corresponds to a
classical object, since the repeller contains a single orbit. Smoothing the two window edges with a ramp of four sites
separates two groups. The separate resonance with modulus near $0.48$--$0.49$ does not change (modulus $0.481$, $0.487$ and $0.490$ at the three
values of $N$) and does not depend on $N$, so it comes from the other sharp cut, the discontinuity of the map at
$q=1/2$, which the ramp does not touch. The band, instead, loses about half of its members and the moduli of the remaining ones decrease, from $0.40$--$0.45$ to
$0.34$--$0.39$: these states are born at the window edges.

So the semiclassical description of a single orbit concerns its multiplet, and only it, for three reasons. First, the
multiplet is the only part of the spectrum that the classical repeller generates: it is the whole spectrum of the
quantization without tails, and smoothing the edges moves its members in the complex plane by only $0.003$. Second, the resonances below the
multiplet are a correction of a different kind, produced by the tails at the cuts, which a theory built on the orbits
and their manifolds does not contain at leading order. Third, these resonances decay faster: the modulus of the separate resonance is $0.69$ times that of the doublet, and that of the band about $0.6$ times, so that after twice the Ehrenfest time, relative to the doublet, they carry less
than $3\,\%$ and $1\,\%$ of the weight. All of them lie below $|\lambda|=0.6$, outside the long-lived
sector.

\paragraph{Tubes and single-orbit states.} Figure~\ref{fig:husimi} compares the Gaussian tubes of $A$ [panels (a) and
(b)] with its single-orbit states [panels (c) and (d)]. The tubes are round, and the same on the left and on the right.
The right single-orbit state is flat along the unstable manifold up to the window edge, and the left one is flat along
the stable manifold \cite{KNPS2006,ErmannCarloSaraceno2009}. In the position basis the right state covers the whole window, with a participation
ratio equal to the number $M$ of its sites at $N=500$, $1000$ and $2000$, while the left state sits on $2.4$ sites next to
the two orbit points. Their normalized overlap is then of order $(2.4/M)^{1/2}$, and the Petermann factor grows as $N$:
its median over the multiplet goes from $119$ to $521$ between $N=500$ and $2000$. The tubes, instead, are normal by
construction.

The Gaussian tube and the single-orbit state share what matters for a seed. Both are localized on the same orbit, both
have $T$ components that the map rotates into one another, and both carry the phases of the multiplet; they differ in
their shape, and with it in their non-normality. They are the two ends of a family of seeds, defined in
Appendix~\ref{app:family}. The member $m$ of the family is obtained by evolving the coherent states of the orbit $m$
steps with an open map in which the orbit is alone, forward for the right vectors and backward for the left ones, and
diagonalizing that map in the space they span. The member $m=0$ is the Gaussian tube. As $m$ grows the states stretch
along the manifolds, the right and left vectors separate, and near the Ehrenfest time the member becomes the
single-orbit state. For a repeller made of a single orbit this is the whole story: the most non-normal member of the
family is the exact long-lived eigenfunction, and no scar function needs to be built.

\section{The generic quantum route to chaos}\label{sec:typical}

\begin{figure}
\includegraphics[width=\columnwidth]{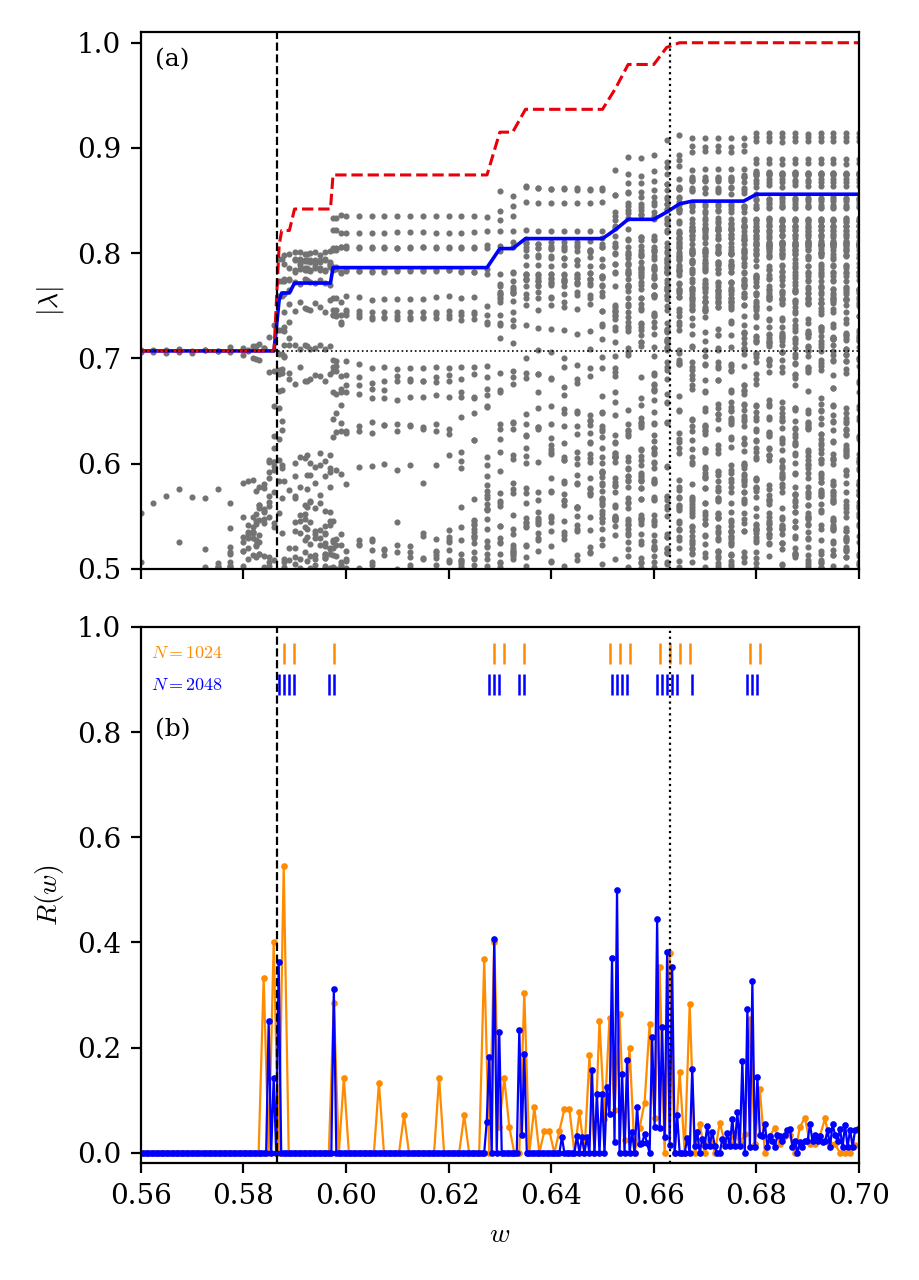}
\caption{The generic route at $q_c=0.46$. (a) Moduli $|\lambda|>0.5$ of the resonances versus the window width $w$,
$N=2048$, computed every $\Delta w=0.0025$, and every $\Delta w=0.001$ for $0.58\le w\le0.60$, around the threshold; with the single-orbit value $2^{-1/2}$ (horizontal dotted line), the classical decay $e^{-\gamma/2}$ (full) and
$\min(1,e^{P(1/2)})$ (dashed). (b) Spectral rearrangement of the long-lived resonances, Eq.~(\ref{eq:rearrangement}), one
point per lattice window, $N=1024$ and $2048$; ticks at the top: steps in which the added cell meets the forward-trapped
set, Eq.~(\ref{eq:classleak}). Vertical lines: threshold $w_c$ (dashed) and $P(1/2)=0$ (dotted).}
\label{fig:typical}
\end{figure}

We now widen the window at fixed center. At $q_c=0.46$ the repeller is the orbit $A$ for every $w$ up to
$w_c=0.58667$, and beyond it a chaotic set in which all periodic orbits are connected with each other. We have checked
the same behavior at $q_c=0.40$, $0.42$ and $0.44$; the way we classify the repellers is described in
Appendix~\ref{app:symb}.

\paragraph{The classical threshold.} How does the entropy appear? Just above $w_c$ new periodic orbits enter the
repeller, with the words $0(01)^n$: a short excursion, the digit $0$, followed by $n$ turns around $A$. They are
homoclinic loops of $A$, orbits that leave $A$ and come back to it. Each of them has a point to the left of $A$, its
lowest point, and it enters the repeller when the left window edge reaches that point, a border collision \cite{NusseYorke1992,ErmannLetter2026}. As $n$ grows these points accumulate at $q^*=1/6$. This value has a simple meaning: $q^*$ is a
preimage of the point $1/3$ of $A$, a point that the doubling map $q\to2q$ mod 1 sends onto $1/3$ in one step, and it lies
outside the window as long as the repeller is $A$ alone. A point just above $q^*$ is sent next to $1/3$, follows $A$ for
a while, and is then expelled from it along the unstable manifold; some of these expelled trajectories come back near
$q^*$, and once $q^*$ is inside the window they can close a loop around $A$ without escaping. The threshold is therefore
reached when the left edge $q_c-w/2$ reaches $q^*$,
\begin{equation}
w_c=2\Bigl(q_c-q^*\Bigr),
\label{eq:wctyp}
\end{equation}
an explicit formula that needs only the preimage $q^*$. It is consistent with the threshold of entropy of the doubling
map with a hole obtained by Glendinning and Sidorov \cite{GlendinningSidorov2015,ErmannP3}. We find the same mechanism at the other three centers: at
$q_c=0.42$ and $0.44$ the single orbit is again $A$, $q^*=1/6$ and $w_c=0.50667$ and $0.54667$; at $q_c=0.40$ it is the
period-5 orbit $00101$, the entering orbits are its homoclinic loops, and $q^*=0.14516$, whose image $9/31$ is a point of
that orbit. Above the threshold the topological entropy grows by steps, from $\htop=0.13$ just above $w_c$ to $0.21$ at $w=0.60$,
$0.28$ at $0.65$ and $0.38$ at $0.68$ ($q_c=0.46$), and the pressure $P(1/2)$ changes sign at $w\simeq0.663$.

\paragraph{The resonances across the threshold.} Figure~\ref{fig:typical}(a) shows how the quantum spectrum follows this
classical behavior. Below $w_c$ there is only the doublet of $A$ at $2^{-1/2}$. Across $w_c$ new long-lived resonances
appear: there are 2 below the threshold, $10$--$11$ just above it and $31$--$36$ at $w=0.65$ ($N=1024$ and $2048$). The
leading resonance lies between the classical decay $e^{-\gamma/2}$ and $e^{P(1/2)}$; we discuss the meaning of the second
curve, a bound proved for smooth maps, in Appendix~\ref{app:pressure}.

\begin{figure}
\includegraphics[width=\columnwidth]{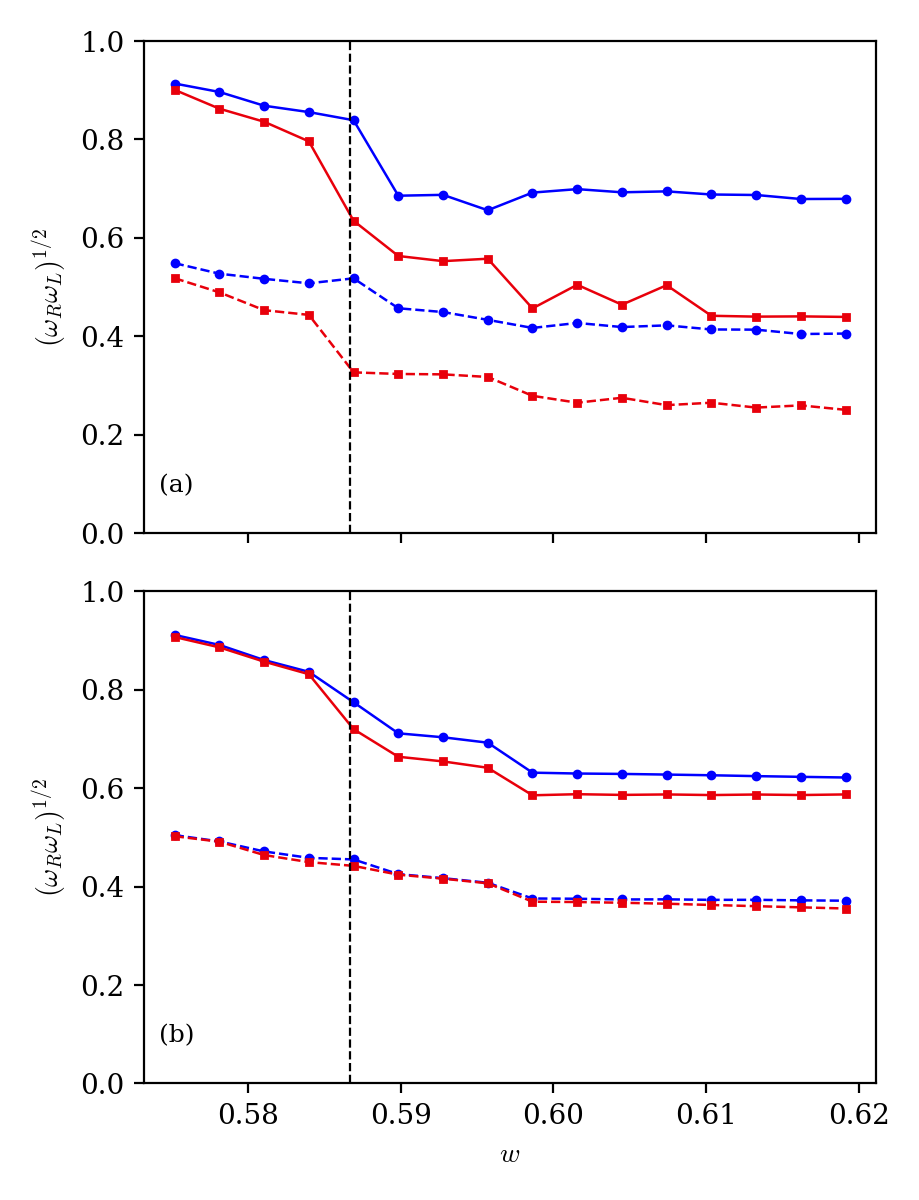}
\caption{Weight of the orbit $A$, $(\omega_R\omega_L)^{1/2}$, in the exact resonances along the generic route ($q_c=0.46$): the two largest values in each window (blue: largest; red: second), for scar functions of $A$ built on its single-orbit states (full lines) and on its
Gaussian tube (dashed). (a) $N=1024$; (b) $N=2048$. Vertical line: $w_c$.}
\label{fig:weightA}
\end{figure}

What happens to the doublet of $A$? The two exact resonances closest to Eq.~(\ref{eq:multiplet}) lie at a distance of $0.003$--$0.03$ from it in the
complex plane below $w_c$ at the four centers ($N=1024$), and at a distance of $0.03$--$0.17$ just above $w_c$: the
multiplet formula stops describing the spectrum. The resonances of $A$, however, are still there. We measure the weight
of $A$ in every exact resonance with the orthogonal projections of its normalized right and left eigenvectors on the
spaces spanned by the right and the left scar functions of $A$, $\omega_R=\|Q_R\psi^R\|^2$ and $\omega_L=\|Q_L\psi^L\|^2$, and take their geometric mean $(\omega_R\omega_L)^{1/2}$. A random state of the window would give about $2/M\simeq0.003$. The scar functions
of $A$ are built with its single-orbit states as seeds, computed in the window $w=1/2$ where $A$ is alone, so that they
carry no information on the rest of the repeller. Figure~\ref{fig:weightA} shows the result. Below $w_c$ the two members
of the doublet have weights $0.80$--$0.91$. Above the threshold, for $w\ge0.59$, the largest weight is $0.66$--$0.70$ at $N=1024$ [Fig.~\ref{fig:weightA}(a)], and at $N=2048$
[Fig.~\ref{fig:weightA}(b)] two resonances keep weights $0.62$--$0.71$ and $0.59$--$0.66$, while the next one has
$0.31$--$0.48$. These two resonances are among the six longest-lived ones, with $|\lambda|\simeq0.77$--$0.81$. With
Gaussian tubes as seeds the weights are smaller, $0.37$--$0.46$ and $0.25$--$0.44$, because a round tube has little
overlap with the stretched states of the resonances. The chaotic set is born from homoclinic loops of $A$ itself, and
the doublet of $A$ becomes two of its longest-lived resonances, which keep the identity of $A$ to a large extent.

\paragraph{Does the spectrum rearrange?} The spectral rearrangement of the long-lived resonances,
Eq.~(\ref{eq:rearrangement}), is shown in Fig.~\ref{fig:typical}(b). While the repeller is a single orbit it is zero.
Above the threshold it is zero in most steps, but it has isolated peaks, and it is large in several consecutive steps
just above $w_c$ and around $w=0.65$. To see what decides whether a step reorganizes the spectrum, we look at what
happens to a resonance when one site, call it $n$, is added at the edge. The new open map contains $H$ as a block,
bordered by one row and one column, and since $|\psi^R\rangle$ and $\langle\psi^L|$ have no component on the new site the
shift of first order in the perturbation vanishes. The leading shift is of second order in the amplitudes that connect
the window with the new site (Appendix~\ref{app:leak}),
\begin{equation}
\delta\lambda=\frac{\langle\psi^L|U|n\rangle\langle n|U|\psi^R\rangle}{(\lambda-U_{nn})\langle\psi^L|\psi^R\rangle},
\qquad |\delta\lambda|=\frac{a_L\,a_R\,K^{1/2}}{|\lambda-U_{nn}|},
\label{eq:leak}
\end{equation}
with $a_R=|\langle n|U|\psi^R\rangle|/\|\psi^R\|$ the amplitude that the right state sends into the new site in one step,
and $a_L=|\langle\psi^L|U|n\rangle|/\|\psi^L\|$ the amplitude with which the new site feeds the left state. To test this
formula we compare, for all the long-lived resonances of all the steps at $N=1024$, the predicted shift $|\delta\lambda|$
with the actual one. We are interested in whether the formula tells
which resonances move more and which move less, not in the precise value of each shift, so we use Spearman's
coefficient. It is computed as follows: we order the predicted shifts from the smallest to the largest and number them
$1,2,3,\dots$ in that order; we do the same with the actual shifts; Spearman's coefficient is the ordinary correlation
coefficient between the two numbers assigned to each resonance. It is one when the two orderings coincide, zero when
they are unrelated, and it is not affected by how large the shifts are. It is $0.98$--$1.00$, and the fraction of
resonances with $|\delta\lambda|>s/2$ reproduces $R(w)$ window by window. Of the three factors in Eq.~(\ref{eq:leak}),
$a_R$ stays at $0.02$--$0.03$, because the right states are spread along the unstable manifold over the whole window and
send a steady flux through the edges, and $K^{1/2}$ varies smoothly between $10$ and $40$. The factor that changes from
step to step, by factors $10$--$100$, is $a_L$. The left states live on the stable manifolds, that is, on the
forward-trapped set, so $a_L$ is large only when the new site contains points that stay in the window.

It turns out that the question we are trying to answer here is mainly classical. For each step we take the cell of width $1/N$ of the
added site and compute the fraction of its points whose doubling-map orbit enters the old window and stays in it for
$\log_2N$ steps, relative to the same fraction for an average point of the window (Appendix~\ref{app:steps}). This ratio, $r_n$ of Eq.~(\ref{eq:classleak}), is either zero, when the cell falls in a gap of the forward-trapped set, or between $1$ and $30$, when the cell meets it.
The steps of the second kind are marked at the top of Fig.~\ref{fig:typical}(b). At $N=1024$ they are 15 of the 145
steps; in them the median of $Ma_L^2$ over the long-lived resonances, which equals one for a left state spread uniformly
over the window, is $11$ and the rearrangement is $0.30$ on average,
while in the 130 steps in which the added cell falls in a gap of the forward-trapped set the median of $Ma_L^2$ is $0.03$
and the rearrangement is $0.04$. The long-lived spectrum reorganizes strongly in the steps in which the added cell meets the forward-trapped set, which are the steps in which the classical repeller grows, and hardly elsewhere. The peaks come in groups just above
$w_c$ and near $w=0.65$ because there the cascades of entering orbits make the edge meet the trapped set at many
consecutive sites. In the steps in which the new site falls in a gap only the tails reach it, and the long-lived
resonances move by amounts of order $1/N$: their median shift per step is $(2$--$3)\times10^{-3}$ at $N=1024$, and it
decreases by about a factor two at $N=2048$. The fraction of steps that meet the trapped set also decreases with $N$,
from $10\,\%$ at $N=1024$ to $8\,\%$ at $N=2048$, as the rearrangement concentrates on the windows where the entropy
changes.

The resonances below the long-lived sector follow a different rule. Those between $0.3$ and $0.6$, which come from
diffraction at the edges (see also Sec.~\ref{sec:one}), move in the complex plane by $(1$--$3)\times10^{-2}$ per step, an amount that does not depend on $N$ and changes by only $10$--$35\,\%$ between steps that meet the trapped set and steps that do not. Their
shape is set by the sites next to the edges, and adding one site changes them by the same amount whatever the repeller
does. There are therefore two populations of resonances with different rules: the diffractive ones move at every step,
and the long-lived ones, which the repeller generates, move only when the repeller changes.

\begin{figure}
\includegraphics[width=\columnwidth]{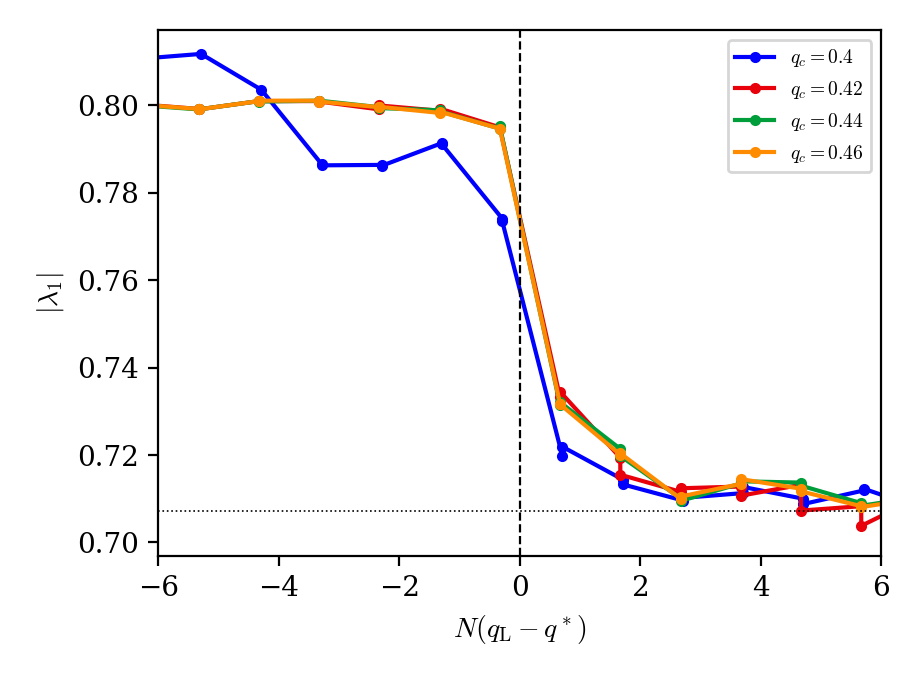}
\caption{Sharpness of the quantum threshold on the generic routes, $q_c=0.40$, $0.42$, $0.44$ and $0.46$, $N=2048$: modulus
$|\lambda_1|$ of the longest-lived resonance versus the signed distance $N(q_{\rm L}-q^*)$, in lattice sites, between the left window edge $q_{\rm L}$ and the accumulation point $q^*$ (negative: $q^*$ is inside the window). Horizontal dotted line: $2^{-1/2}$.}
\label{fig:sharp}
\end{figure}

\paragraph{How sharp is the quantum threshold?} The tails let some amplitude reach points just outside the window.
Does the quantum map feel the new orbits before they enter the window classically? We measure, for every lattice window
around $w_c$, the distance in sites between the left edge and $q^*$, and the modulus of the longest-lived resonance
(Fig.~\ref{fig:sharp}). At all four centers and for $N=512$, $1024$ and $2048$ (Fig.~\ref{fig:sharp} shows $N=2048$; the other two are not shown) the
modulus of the longest-lived resonance jumps from $0.71$--$0.74$, including the precursor described below, to about $0.80$
exactly when the site that contains $q^*$ enters the window, and the curves for different $N$ coincide when
the distance is measured in sites. Up to two or three sites before the jump the long-lived sector is still the doublet
of $A$, with $R=0$. In the last one or two sites a small precursor appears: one or two resonances cross $|\lambda|=0.6$,
the doublet deforms, and the modulus of the longest-lived resonance rises to $0.72$--$0.74$. At the same time the number of diffractive resonances
grows by $15$--$25\,\%$, a weak anticipation that stays below the long-lived sector. The quantum threshold is thus as
sharp as the lattice allows, up to one or two sites, as found at $q_c=1/2$ in Ref.~\cite{ErmannP3}, and the orbits outside the window are felt through the tails of the nearest sites.

\paragraph{Just above the threshold.} How well does the semiclassical theory describe the young chaotic set? The
protocol of Ref.~\cite{Novaes2009}, designed for fat repellers, works as follows. The dimension is a power of two,
$N=2^n$; the basis contains the scar functions, Eq.~(\ref{eq:scar}), of all the periodic orbits of the repeller with
period up to $n+1$, built on Gaussian tubes; and the propagation time is $\tau=n$. We apply it at $N=2048$ and $w=0.592$, $0.005$ above $w_c$. The young
chaotic set has few short orbits: the protocol uses four orbits, $A$ and its homoclinic loops $0(01)^n$ of periods 7, 9
and 11, for 10 long-lived resonances. The median spectral error of the long-lived resonances is $6.6\times10^{-3}$. To
judge this value we compare it with the distance from each long-lived resonance to its nearest long-lived neighbour,
whose median is $0.32$: the typical error is about $2\,\%$ of the typical separation between resonances. The largest
error, $0.09$, is however a sizable fraction of that separation, and three of the ten resonances are reproduced only to
$0.02$ or worse.

\begin{figure}
\includegraphics[width=\columnwidth]{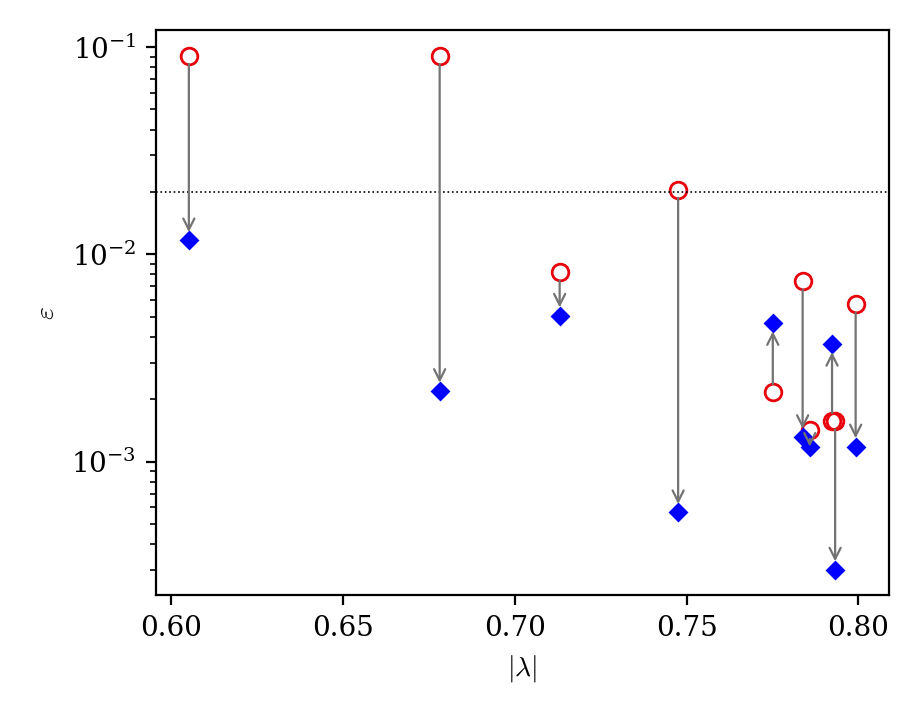}
\caption{Just above the threshold of the generic route, $q_c=0.46$, $w=0.592$, $N=2048$: spectral error, Eq.~(\ref{eq:error}), of each long-lived resonance
versus its modulus, for scar functions built on the orbits of period up to $\log_2N+1$, with Gaussian tubes (open
circles) and with the isolated single-orbit seed, member $m=6$ of the family, for $A$ and the two loops that can be isolated and the Gaussian tube for the loop of period 11 (full diamonds); the arrows join the two errors of each resonance. Dotted line:
$\varepsilon=0.02$.}
\label{fig:seedsgeneric}
\end{figure}

Could the family of single-orbit states of Sec.~\ref{sec:one} be used as seeds here? To compute the
single-orbit state of an orbit we need an open map in which that orbit is alone. A natural choice is to keep, inside the
window, only the dyadic intervals of width $2^{-k}$ that contain the points of the orbit, with $k$ the smallest number of
binary digits that identifies its itinerary: a trajectory that stays in these intervals must then follow the orbit (Appendix~\ref{app:symb}). We call these
intervals the mask of the orbit. The single-orbit state is meaningful only when each interval contains a few lattice sites,
$2^{n-k}\gtrsim4$. A homoclinic loop $0(01)^n$, however, differs from $A$ only in the number of turns it makes around it,
so that it is identified only by reading its whole period, $k=T$, and the intervals of the loops of period $T\ge n$
contain $2^{n-T}\le1$ sites, at any $N$. The same property makes the loops mix with $A$: they follow it closely for most
of their period. At $w=0.592$ and $N=2048$ the loops of period 7 and 9 have 16 and 4 sites per interval and can be
isolated, while the loop of period 11 has only one and cannot. We give $A$ and the two shorter loops the member $m=6$ of
the family of Appendix~\ref{app:family}, computed with the open map of their own masks, which at this $N$ ($t_E=5.5$) is close to the single-orbit state (Appendix~\ref{app:family}), and keep the Gaussian tube for the loop of period 11. Figure~\ref{fig:seedsgeneric}
shows the change of the error of each long-lived resonance (arrows): 8 of the 10 improve, all ten are now reproduced within $0.02$, the median error goes from $6.6\times10^{-3}$ to $1.7\times10^{-3}$, and the largest one from $0.09$ to
$0.012$. Just above the threshold, where only the longest loop escapes isolation, the single-orbit seeds improve the
description of the young chaotic set substantially.

\section{An exceptional route: non-transitive repellers}\label{sec:rare}

At some centers the route does not go directly from one orbit to a chaotic set: before the entropy appears, the repeller
has pieces joined in one direction only, and it is not transitive (Appendix~\ref{app:symb}). We follow one such route,
$q_c=0.4975$, close to the Thue-Morse route of $q_c=1/2$ \cite{ErmannP3}. Its first two orbits, $A=01$ and $C=0011$, are the
first two cycles of the Thue-Morse cascade, which here stops after its second step \cite{ErmannP3,GlendinningSidorov2015}.
The route is exceptional in a useful way: a single stage of it combines the minimal elements of the two ends of the
route, single orbits as at the thin end, and a chaotic set as at the fat end.

\begin{figure}
\includegraphics[width=\columnwidth]{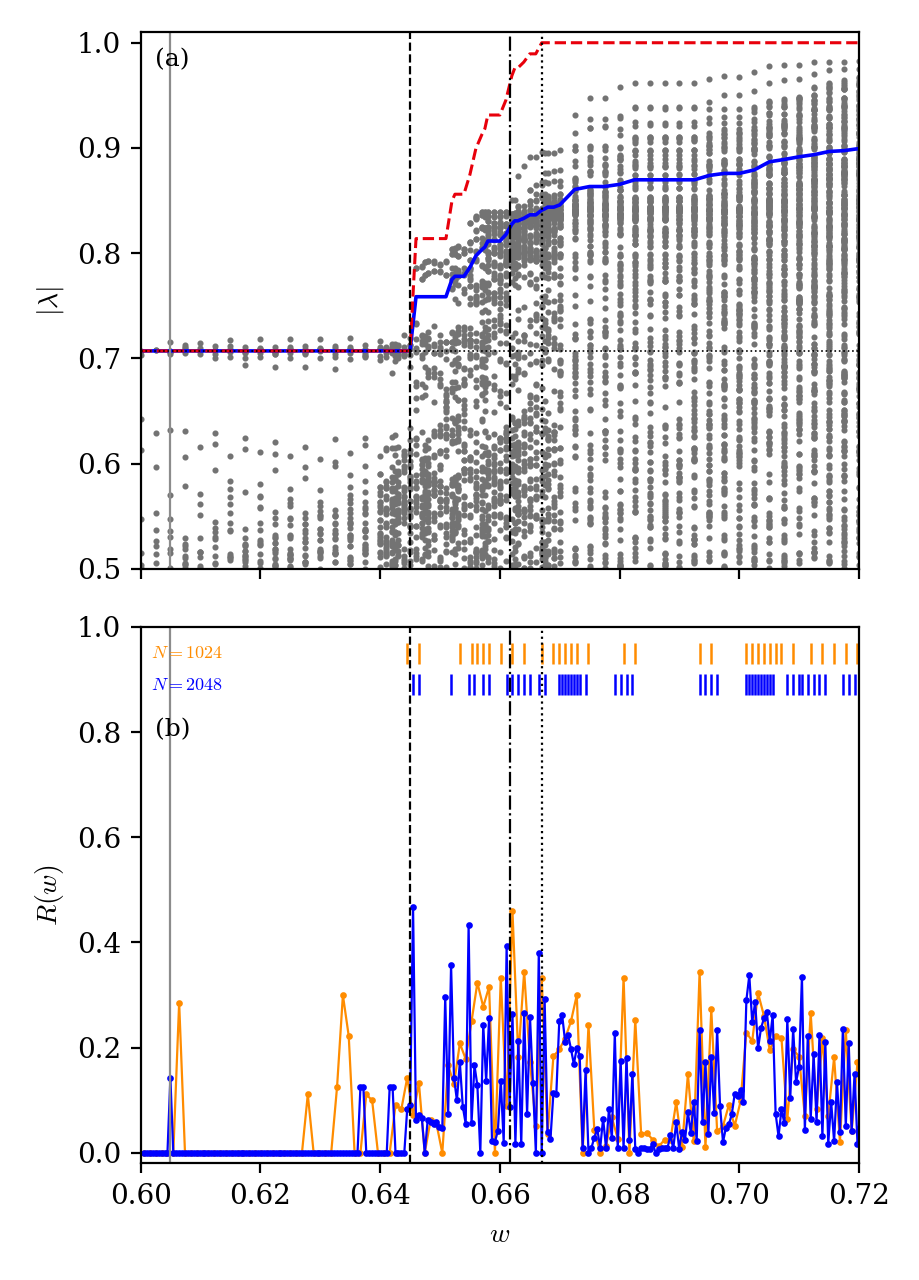}
\caption{The exceptional route, $q_c=0.4975$. (a) Moduli $|\lambda|>0.5$ versus $w$, $N=2048$, computed every
$\Delta w=0.0025$, and every $\Delta w=0.001$ for $0.64\le w\le0.67$, between $w_c$ and $w_A$; with $2^{-1/2}$ (horizontal
dotted line), $e^{-\gamma/2}$ (full) and $\min(1,e^{P(1/2)})$ (dashed). (b) Spectral rearrangement $R(w)$ of the
long-lived resonances, $N=1024$ and $2048$, with the steps in which the added cell meets the forward-trapped set
(ticks). Vertical lines: entry of the orbit $C$, $w_C$ (thin full), entropy threshold $w_c$ (dashed), $w_A$
(dash-dotted) and $P(1/2)=0$ (dotted).}
\label{fig:rare}
\end{figure}

The resonances along the route are shown in Fig.~\ref{fig:rare}(a). The repeller goes through
four stages, separated by three widths. Up to $w_C=2(4/5-q_c)=0.605$ \cite{ErmannLetter2026} it is the orbit $A$ alone. At $w_C$ the right edge
reaches the point $4/5$ of the 4-orbit $C=\{1/5,2/5,4/5,3/5\}$, with word $0011$, and from there on the repeller is made
of $A$, $C$ and the heteroclinic orbits that go from $A$ to $C$; no orbit goes back, and the entropy is still zero. At
the entropy threshold $w_c=0.645$ a cascade of orbits that loop around $C$ enters and a chaotic set appears, which does
not contain $A$. Finally, at $w_A=0.6617$ the orbit $A$ joins the chaotic set. We describe these stages in turn.

\begin{figure}
\includegraphics[width=0.85\columnwidth]{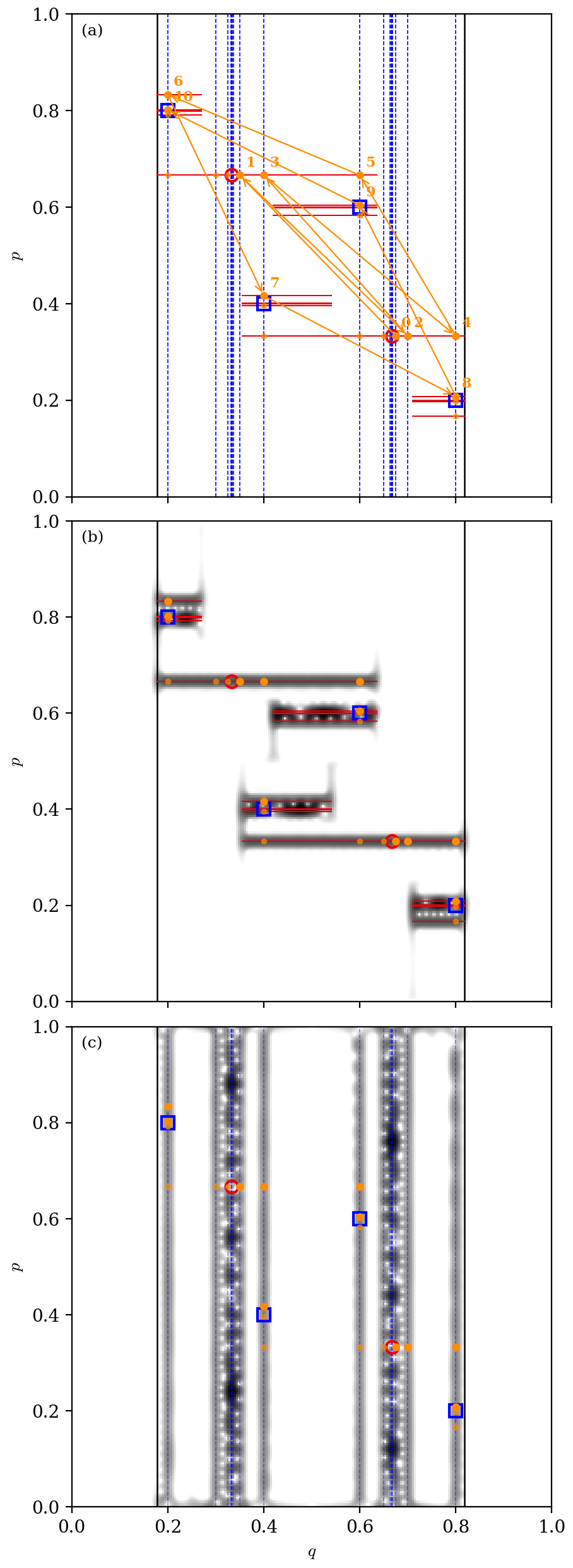}
\caption{Two orbits joined in one direction, window E ($w=0.64$, $q_c=0.4975$; black lines: window edges). (a) Classical skeleton (see text). (b), (c) Husimi densities (log scale) of the exact right eigenvector of a resonance of $A$ ($|\lambda|=0.713$) and of the left eigenvector of a resonance of $C$ ($|\lambda|=0.719$), $N=2000$, with the skeleton.}
\label{fig:skeleton}
\end{figure}

\paragraph{Two orbits joined in one direction.} We use the window E, $w=0.64$, between $w_C$ and $w_c$. Figure~\ref{fig:skeleton}(a) shows its classical skeleton: the points of $A$ (red circles) and of $C$ (blue squares), the pieces of the unstable manifold of $A$ that lie inside the window (horizontal red lines), the stable manifold of $C$ (vertical blue dashed lines), and a heteroclinic orbit from $A$ to $C$ (orange dots joined by arrows and numbered by time step; the smaller orange dots belong to other heteroclinic orbits). The exact eigenvectors follow the classical path: the right eigenvector of a resonance of $A$
runs along the heteroclinic orbit into the points of $C$ [Fig.~\ref{fig:skeleton}(b)], and the left eigenvector of a
resonance of $C$ runs along it backwards to $A$ [Fig.~\ref{fig:skeleton}(c)]. Since probability flows from $A$ to $C$ and
not back, the open map is nearly triangular in a basis made of the states of $A$ followed by those of $C$,
\begin{equation}
H\simeq\begin{pmatrix}\Lambda_A&V_b\\V_f&\Lambda_C\end{pmatrix},
\label{eq:block}
\end{equation}
with $\Lambda_{A,C}$ the multiplets, $V_f$ the coupling from $A$ to $C$, which follows the heteroclinic orbits, and $V_b$
the coupling back from $C$ to $A$, which has no classical counterpart. In the Walsh quantization $V_b=0$ exactly. In the Fourier quantization $V_b$ comes from the tails at the sharp cuts, the same mechanism by which a return path
that is classically closed is crossed in the precursor of Ref.~\cite{ErmannP3}. If $V_b$ were zero the
eigenvalues of Eq.~(\ref{eq:block}) would be exactly those of the two blocks, however large $V_f$, because the
determinant of a block-triangular matrix is the product of the determinants of its diagonal blocks. The coupling $V_f$
would only dress the eigenvectors, as in Fig.~\ref{fig:skeleton}. With $V_b\ne0$ the eigenvalues move, but only through
the product $V_bV_f$, which describes going from $A$ to $C$ and coming back. Appendix~\ref{app:reverse} derives this
precisely: away from a coincidence of the two multiplets a member of the multiplet of $A$ moves by
$\sum_j(V_b)_{kj}(V_f)_{jk}/(\lambda_k-\mu_j)$, of order $1/N$, and when a member of each multiplet coincide, which happens
here exactly when $N$ is a multiple of 30, they repel by an amount of order $N^{-1/2}$.

The resonances of the two orbits are strongly non-normal. Their median Petermann factor goes from $486$ to $2586$ between
$N=500$ and $2000$, as $N^{1.2}$, faster than the $N^{1.07}$ of the multiplet of the single orbit $A$.

\begin{table}
\caption{Window E, 26 values $N=500,560,\dots,2000$: median and interquartile range of the largest spectral error on the
six long-lived resonances, for three bases of six functions described in the text.}
\label{tab:seeds}
\begin{ruledtabular}
\begin{tabular}{lc}
basis & largest error\\
\hline
Gaussian tubes & 0.039 (0.033--0.044)\\
s.o.\ states & 0.013 (0.010--0.022)\\
s.o.\ seeds & 0.006 (0.004--0.010)\\

\end{tabular}
\end{ruledtabular}
\end{table}

\paragraph{Seeds.} Here the single-orbit states themselves can be computed. We compute those of $A$ with the window
$q_c=1/2$, $w=1/2$, where $A$ is alone. For $C$ no single arc does the job, because any arc that contains the four points
of $C$ also contains $1/3$ and $2/3$, so we use the window E with a hole of four sites, a width $4/N$, around $q=1/3$,
which removes $A$; a hole of sixteen sites gives the same results. We compare in Table~\ref{tab:seeds} three bases of six functions: scar functions built on Gaussian tubes; the single-orbit states themselves, without any propagation, which
amounts to diagonalizing the open map in the basis of the individual resonances (s.o.\ states); and scar functions, Eq.~(\ref{eq:scar}), built with the single-orbit states as seeds (s.o.\ seeds). Gaussian tubes give largest spectral errors of $0.03$--$0.04$: up to twice the Ehrenfest time their scar functions remain local and do not resolve the finite-$N$ details of each multiplet. The
single-orbit states contain those details and do better, but in their span the open map is almost triangular, so its
eigenvalues are essentially those of the separate orbits. The best choice is to use them as seeds of scar functions,
whose terms are propagated by the open map of the full window, which adds the heteroclinic tails and the true edges while
keeping the construction local.

How significant is this improvement? With the single-orbit seeds the error is smaller than with Gaussian tubes for all
26 values of $N$, by a median factor of $6.0$, and smaller than without propagation, again for all 26 values, by a median
factor of $2.4$. How precise are these medians? They are computed from 26
values of $N$, and another set of values of $N$ would give somewhat different ones. We estimate this uncertainty with the
bootstrap, which uses the measured ratios themselves in place of their unknown distribution. From the 26 ratios we build
a new list of 26 by drawing one of them at random, 26 times, each time from the complete list; a ratio can therefore be
drawn several times and another one not at all (sampling with replacement). The median of the new list is one possible
outcome of repeating the whole calculation with other values of $N$. We repeat the drawing $10^4$ times and keep the
interval that contains the central $95\,\%$ of the $10^4$ medians, a $95\,\%$ confidence interval. It is $4.7$--$7.3$ for the
ratio to Gaussian tubes and $2.0$--$2.5$ for the ratio to the non-propagated states, far from one in both cases. The improvement over the non-propagated states is also physically significant: with propagation the
error falls below the distance between the exact resonances and the multiplet formula, Eq.~(\ref{eq:multiplet}), for all
26 values of $N$, while without propagation it does so for only 10. 

\paragraph{The entropy threshold.} As the window widens further the entropy appears through a different cascade
(Appendix~\ref{app:symb}). The new orbits have the words $(001011)(0011)^n$: a leg $001011$ that passes near $A$ and
returns to $C$, followed by $n$ turns around $C$. They loop around $C$, not around the old orbit $A$. They enter through
the left edge in the order of decreasing $n$, their lowest points accumulate at $q^*=7/40$, a preimage of a point of $C$
in the sense of Sec.~\ref{sec:typical} (three applications of the doubling map send $7/40$ onto $2/5$), and the threshold
is again given by Eq.~(\ref{eq:wctyp}), $w_c=2(q_c-q^*)=0.645$, with the period-6 orbit $001011$ entering last at
$w_6=0.645794$. The entropy grows by steps, and once the period-6 orbit has entered it is $\htop=0.1406$
(Appendix~\ref{app:symb}).

\begin{figure}
\includegraphics[width=\columnwidth]{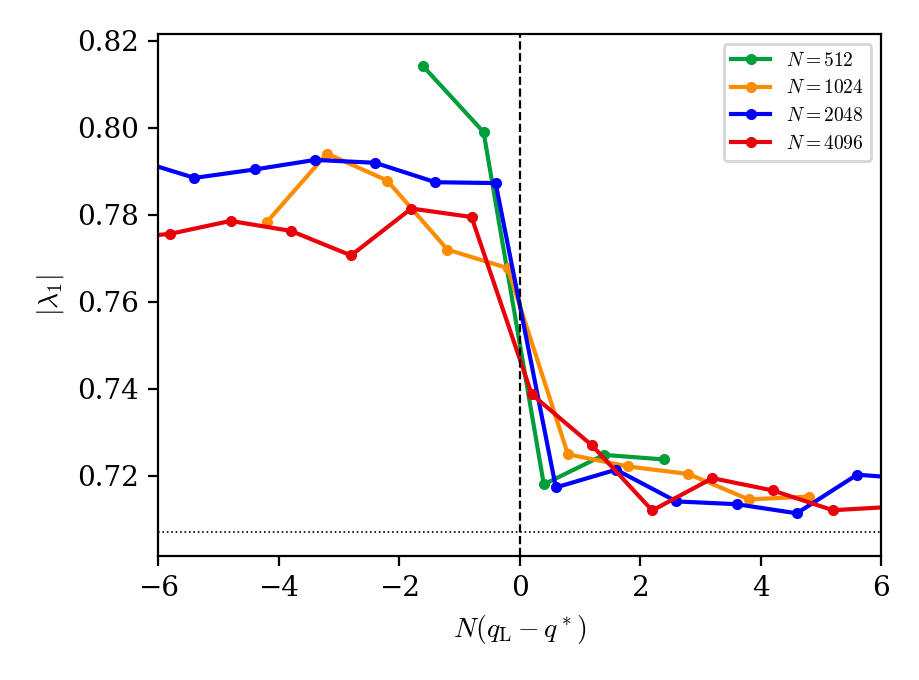}
\caption{Sharpness of the quantum threshold on the exceptional route, $q_c=0.4975$, $N=512$ to $4096$: modulus
$|\lambda_1|$ of the longest-lived resonance versus the signed distance $N(q_{\rm L}-q^*)$, in lattice sites, between the left window edge $q_{\rm L}$
and $q^*=7/40$. Horizontal dotted line: $2^{-1/2}$.}
\label{fig:sharpE}
\end{figure}

The quantum threshold is again sharp to within one or two sites (Fig.~\ref{fig:sharpE}, $N=512$ to $4096$; see also
Ref.~\cite{ErmannP3}), with a small precursor at $N=4096$: one or two sites before the jump the modulus of the longest-lived resonance rises
to $0.727$--$0.739$. Since the period-6 orbit lies only
$7/40-11/63=4\times10^{-4}$ below $7/40$, for $N<2520$ the whole cascade enters within one site and the quantum threshold
is a single jump.

What makes this route different is the fate of $A$. Its point $1/3$ has the preimage $1/6$, and the left edge reaches it
only at $w_A=2(q_c-1/6)=0.6617$. Between $w_c$ and $w_A$ the repeller has two pieces joined in one direction: $A$, and a
young chaotic set $\mathcal J$ generated by $C$ and the loops. Orbits go from $A$ to $\mathcal J$ but not back, so the
triangular structure of Eq.~(\ref{eq:block}) survives the threshold with $C$ replaced by $\mathcal J$, and the long-lived
spectrum is the union of the doublet of $A$ and the resonances of $\mathcal J$, up to corrections of order $1/N$. Only beyond
$w_A$ does a return path open, and $A$ becomes part of the chaotic set. On the generic route these two events coincide:
the chaotic set is born around the single orbit itself, at its own preimage.

\begin{figure}
\includegraphics[width=\columnwidth]{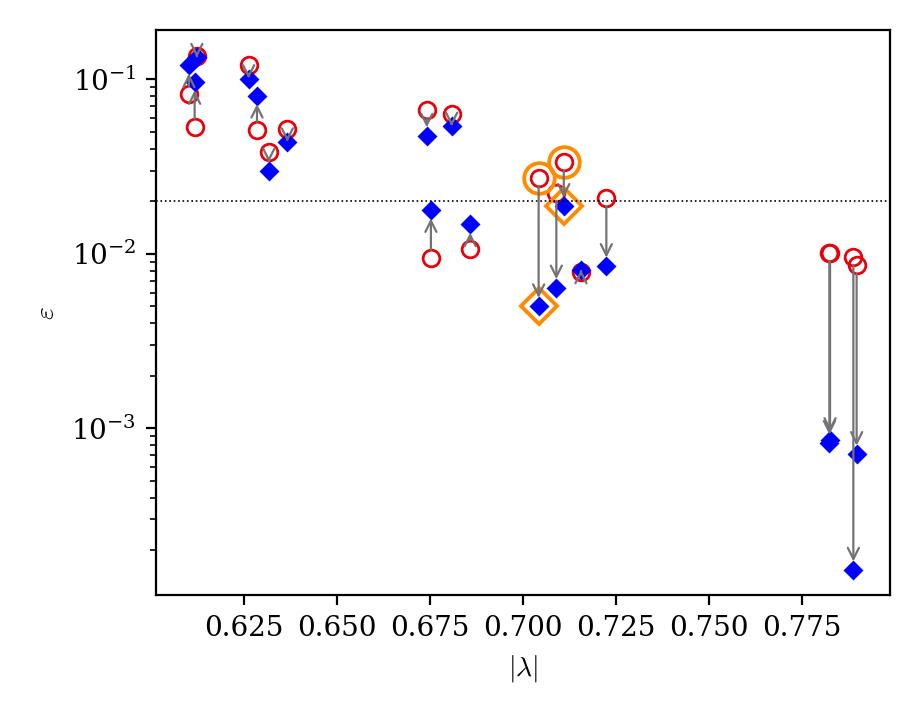}
\caption{Just above the threshold of the exceptional route, $w=0.65$, $N=2048$: spectral error, Eq.~(\ref{eq:error}), of
each long-lived resonance versus its modulus, for scar functions built on the orbits of period up to
$\log_2N+1$: Gaussian tubes (open circles) and, for every orbit, its isolated single-orbit seed, member $m=6$ of the
family (full diamonds); the arrows join the two errors of each resonance. Large symbols: the doublet of $A$. Dotted
line: $\varepsilon=0.02$.}
\label{fig:firstwall}
\end{figure}

\paragraph{Just above the threshold.} The window $w=0.65$ lies $0.005$ above $w_c$, as the window $w=0.592$ of the
generic route in Sec.~\ref{sec:typical}, and the young chaotic set $\mathcal J$ has just appeared. At $N=2048$ the
long-lived sector contains 20 resonances: the
doublet of $A$, the 7th and 9th longest-lived ones, and the resonances of $\mathcal J$, whose longest-lived member has
$|\lambda|=0.79$. The protocol of Sec.~\ref{sec:typical} uses here four orbits, $A$, $C$ and the first two orbits of the
cascade, of periods 6 and 10, because the cascade has no other orbit of period up to $\log_2N+1$. With them the median
spectral error of the long-lived resonances is $3.0\times10^{-2}$, against a median distance of $0.15$ between each
long-lived resonance and its nearest long-lived neighbour; the four longest-lived resonances are reproduced to about
$10^{-2}$, while the largest error is $0.14$ (Fig.~\ref{fig:firstwall}, open circles). As on the generic route, the
young chaotic set has few short orbits.

Each piece of the repeller needs its own scar functions. The orbit $A$, which has not joined the chaotic set, can be
isolated in the window $w=1/2$. Using its single-orbit state as seed, and keeping Gaussian tubes for the other three
orbits, the spectral error of the doublet of $A$ falls from $0.04$--$0.05$ to $0.012$--$0.014$ at $N=1024$ and to $0.009$
at $N=2048$.

The orbits of the cascade can be isolated too. Unlike some of the homoclinic loops of the generic route, they are identified by
short blocks of their itinerary ($k=8$ for the orbit $0010110011$, of period 10), and the masks of dyadic intervals of
Sec.~\ref{sec:typical} isolate all four orbits of the protocol, with at least 8 sites per interval at $N=2048$. We give
every orbit its own seed, the member $m=6$ of the family of Appendix~\ref{app:family}, which at $N=2048$ ($t_E=5.5$) is close to the single-orbit state.
Figure~\ref{fig:firstwall} compares the error of each long-lived resonance with the
two choices of seeds (arrows). The gain is largest for the longest-lived resonances: the error of the four
longest-lived ones falls from about $10^{-2}$ to below $10^{-3}$. Overall, 14 of the 20 resonances improve, among them the
doublet of $A$, and the median error falls from $3.0\times10^{-2}$ to $1.8\times10^{-2}$. The resonances with the smallest
moduli, $|\lambda|\simeq0.61$--$0.63$, which are the worst reproduced with either choice, do not improve.

\begin{figure}
\includegraphics[width=\columnwidth]{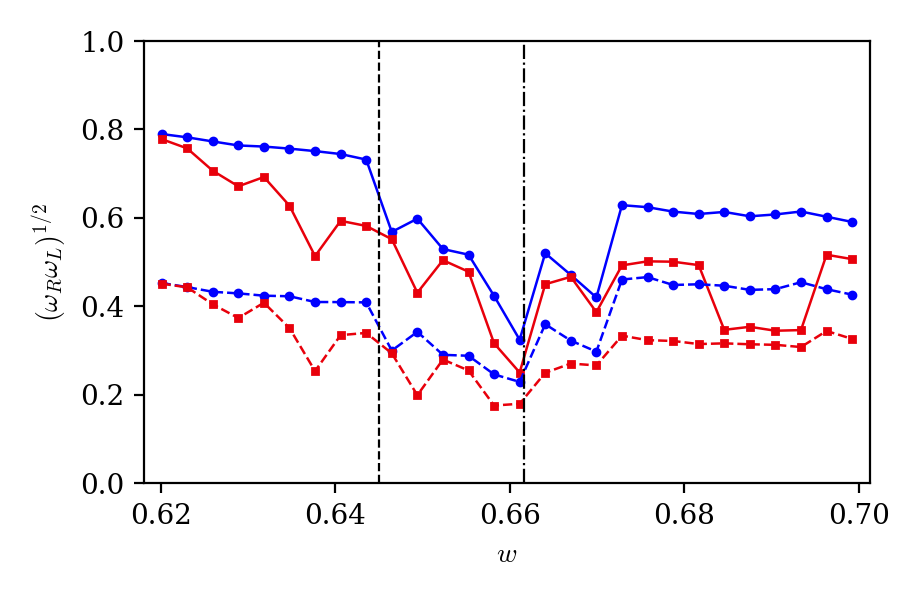}
\caption{Weight of the orbit $A$, $(\omega_R\omega_L)^{1/2}$, in the exact resonances along the exceptional route ($q_c=0.4975$,
$N=1024$): the two largest values in each window (blue: largest; red: second), for scar functions of $A$ built on its single-orbit states (full) and
on its Gaussian tube (dashed). Vertical lines: $w_C$ (thin full), $w_c$ (dashed), $w_A$ (dash-dotted).}
\label{fig:weightAE}
\end{figure}

\paragraph{The doublet of $A$ along the route.} We follow the weight of $A$ in the exact resonances with the same
measure as in Sec.~\ref{sec:typical}, scar functions of $A$ built on its single-orbit states (Fig.~\ref{fig:weightAE}).
Up to $w_c$ the two members of the doublet have weights $0.51$--$0.79$, and they are among the six longest-lived resonances. Between
$w_c$ and $w_A$ the weights decrease to $0.42$--$0.60$ and $0.32$--$0.55$, and the doublet falls between the 11th and the 22nd place in order of decreasing modulus, below the resonances of $\mathcal J$. At $w_A$ the mixing is largest, with weights $0.32$ and $0.25$. Beyond it the weight of $A$ comes
back: for $w\ge0.673$ one resonance carries $0.59$--$0.63$, at $|\lambda|\simeq0.87$, and the next ones $0.35$--$0.52$,
among them the second or third longest-lived resonance, with $|\lambda|\simeq0.93$--$0.95$.

The return of the weight of $A$ is tied to the entry of its own homoclinic loops. The width $w_A$ is the one at which
the left edge reaches $1/6$, the preimage of the point $1/3$ of $A$, so that at $w_A$ the orbit $A$ undergoes the
transition of the generic route: its homoclinic loops $0(01)^n$ enter the repeller, one after another, at the widths
$2(q_c-q_n)$, with $q_n$ the lowest point of each loop. The loops with $n=4$, $3$ and $2$ enter at $w=0.6623$, $0.6643$ and
$0.6724$. While they enter the added cell meets the trapped set at almost every step [Fig.~\ref{fig:rare}(b)], and the
doublet of $A$, which sits at $|\lambda|\simeq0.70$--$0.79$, in the middle of the band of resonances of $\mathcal J$, mixes
with them: the coupling back from $\mathcal J$ to $A$ is no longer only diffractive, because the loops provide a classical
return path. We can follow this mixing with the weight of the resonance of $A$ on the scar functions of the loops,
built on their Gaussian tubes, which we compute also before the loops belong to the repeller to know the part of this
weight that comes only from the geometric overlap of the two sets of functions. Before $w_c$ this geometric overlap alone gives a weight of $0.49$--$0.53$. While the loops enter, $0.663\le w\le0.671$, the resonance with the largest weight of $A$ has a weight
$0.58$--$0.62$ on the loops, above that value, and only $0.45$--$0.48$ on $A$: the resonance of $A$ and those of its loops
are mixed. Once the loop with $n=2$ has entered, $w\ge0.675$, the weight of that resonance on $A$ returns to
$0.59$--$0.63$, its weight on the loops falls to $0.36$--$0.39$, below the geometric value, and the loops are carried by
other resonances, with weights up to $0.42$--$0.54$. Its weight on the scar functions of $C$ is zero at all widths. The
revival is therefore the separation of the resonance of $A$ from those of its loops once the loops with $n\ge2$ have entered (the loop $001$, with $n=1$, enters only at $w=0.709$),
as on the generic route above $w_c$, where the weight of $A$ on its resonance is $0.66$--$0.70$. The difference with the
generic route is that here the chaotic set generated by $C$ existed before, so the resonance of $A$ is not the
longest-lived part of the spectrum, which belongs to $\mathcal J$.

\paragraph{Does the spectrum rearrange?} The rearrangement of the exceptional route is shown in Fig.~\ref{fig:rare}(b),
with the steps in which the added cell meets the forward-trapped set, computed as in Sec.~\ref{sec:typical}. Between
$w=0.60$ and $0.72$ there are 34 such steps out of 124 at $N=1024$, many more than on the generic route, because the
cascades of loops around $C$ and, after $w_A$, around $A$ fill the region swept by the left edge. In these 34 steps the
median of $Ma_L^2$ over the long-lived resonances is $6.5$ and the rearrangement is $0.28$ on average; in the remaining
90 steps, in which the added cell falls in a gap of the forward-trapped set, the median of $Ma_L^2$ is $0.09$ and the
rearrangement is $0.07$. The window between $w_c$ and $w_A$ is not singled out by the rearrangement: what distinguishes
it is the survival of the doublet of $A$ as a separate piece. The peak of $R$ at $w\simeq0.605$ is the entry of $C$ at
$w_C$, a step in which the added cell meets the trapped set. Between $w_C$ and $w_c$ the repeller is made of $A$ and $C$,
and its long-lived resonances are the six members of their multiplets, at a distance of $0.002$--$0.02$ from
Eq.~(\ref{eq:multiplet}) in the complex plane.
The sector $|\lambda|>0.6$, however, also contains two or three resonances with $|\lambda|\simeq0.60$--$0.64$ that are far
from both multiplets. They are diffractive resonances, born at the edges, of the kind of Sec.~\ref{sec:typical}, whose modulus happens to exceed the cutoff:
each added site moves them in the complex plane by up to $0.06$, against at most $0.03$ for the multiplets. Since they change at every step, at $N=1024$ they produce two peaks of $R$ at $w\simeq0.634$, although the classical repeller does not change there. These peaks are a finite-size effect: at $N=2048$ the rearrangement stays below $0.12$ in this interval. At $w=0.72$ the number of long-lived
resonances grows as $N^{0.67}$--$N^{0.69}$ between $N=256$ and $2048$, close to the fractal Weyl exponent $\htop/\ln2=0.694$ \cite{LinZworski2002,LuSridharZworski2003,NonnenmacherZworski2007,ErmannP3}.

\section{The fat end and the identity of the orbits}\label{sec:fat}

At the end of the route the repeller has large entropy. We take the window $q_c=0.4975$, $w=0.72$. It excludes the corner
$q=0$, where the fixed points meet at the discontinuity of the map \cite{ErmannLetter2026}, and its repeller is a chaotic set with
$\htop=0.481$, so that $P(1/2)=0.135>0$. As is known for fat repellers \cite{Novaes2009,Pedrosa2012}, the protocol
described in Sec.~\ref{sec:typical} reproduces the long-lived resonances: the median spectral error is below $10^{-7}$ at
$N=512$ and $1024$, and the largest one below $10^{-4}$.

The accuracy of the protocol reflects how many short orbits the repeller has. Windows of similar width can have very different
numbers of periodic orbits, because the number of orbits with period up to $T$ grows as $e^{\htop T}$. With all orbits of
period up to 10 at $N=512$, the window $q_c=0.46$, $w=0.70$ ($\htop=0.382$) has 16 orbits and $D=117$ scar functions;
the window $q_c=0.4975$, $w=0.70$ ($\htop=0.428$) has 23 orbits and $D=178$; and the fat end has 36 orbits and $D=284$,
while the three windows have $358$--$369$ sites. The number of scar functions per long-lived resonance is similar in the
three cases, between $2.5$ and $3$, so the basis is the right size for the long-lived sector in all of them. What changes
is how much of the window the short orbits fill: $D/M$ is $0.33$, $0.50$ and $0.77$, and the median error is
$5\times10^{-3}$, $4\times10^{-4}$ and $7\times10^{-8}$. The more short orbits the repeller has, the more completely their
scar functions describe its long-lived resonances, and at the fat end the errors stay below $10^{-4}$, while the median
distance between neighbouring long-lived resonances is $0.06$--$0.1$. Single-orbit
states, which are the natural seeds at the thin end, are not needed here.

\begin{figure}
\includegraphics[width=\columnwidth]{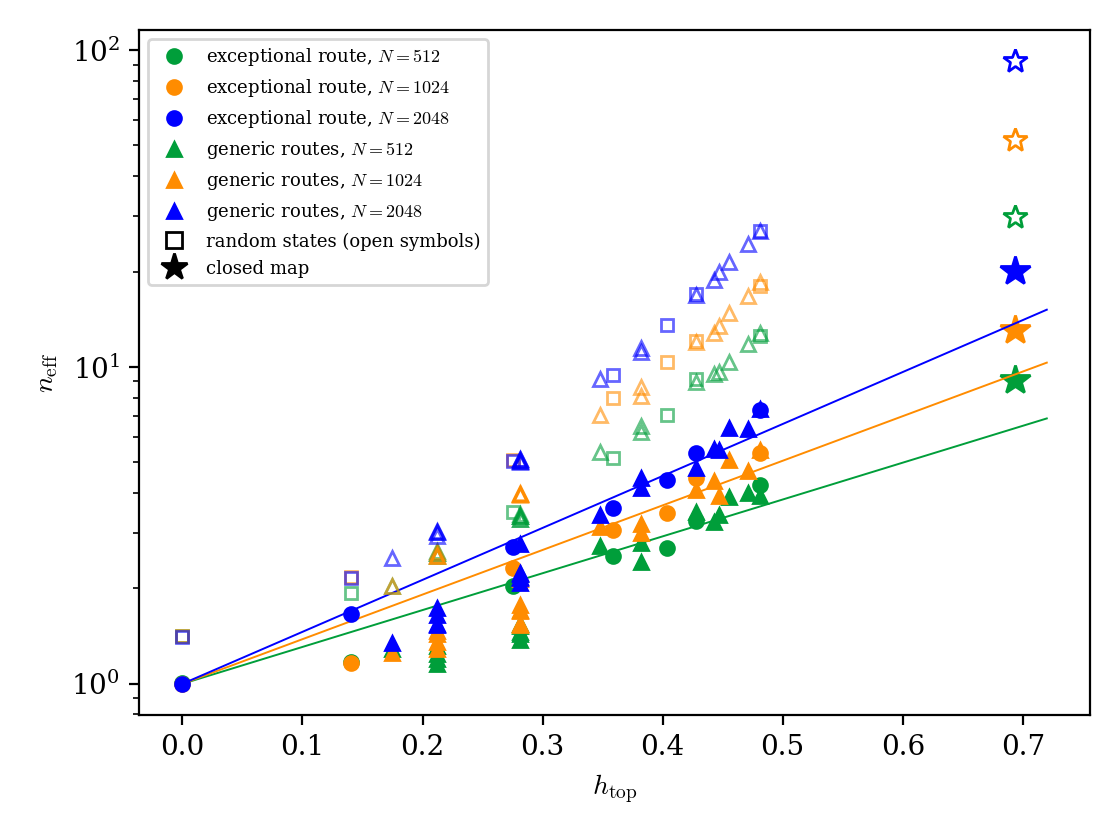}
\caption{Effective number of orbits $n_{\rm eff}$, Eq.~(\ref{eq:identity}), versus the topological entropy. Full circles:
windows at $q_c=0.4975$, $w=0.62$--$0.72$, at $N=512$, $1024$ and $2048$; the last one is the fat end. Full triangles: windows of the generic routes at $q_c=0.42$, $0.44$ and $0.46$, $N=512$, $1024$ and $2048$. Full
stars: eigenstates of the closed map. Open symbols: the random reference of Sec.~\ref{sec:model}. Lines:
Eq.~(\ref{eq:neff}) with the value of $c$ fitted for each $N$.}
\label{fig:neff}
\end{figure}

\paragraph{Do the orbits keep their identity?} We now return to the question of the introduction, with the effective
number of orbits of Eq.~(\ref{eq:identity}), computed with Gaussian tubes for all orbits of period up to $\log_2N$ and $\tau=\log_2N$, a basis one period shorter than
that of the protocol of Sec.~\ref{sec:typical}. For each window we take the median of $n_{\rm eff}$ over its long-lived resonances, and this is what Fig.~\ref{fig:neff} shows: each symbol is one window. Since the entropy grows by steps (Appendix~\ref{app:symb}), several windows share the same $\htop$ and lie on the same vertical line. While the repeller has
zero entropy each long-lived resonance belongs to one orbit, $n_{\rm eff}=1$. As the entropy grows the long-lived
resonances are shared by more orbits, but gradually and without any visible change at $P(1/2)=0$. At low entropy,
$\htop\lesssim0.3$, $n_{\rm eff}$ stays between $1.2$ and $2.8$. For larger entropy the windows at $q_c=0.4975$ follow
\begin{equation}
n_{\rm eff}\simeq e^{\htop(t_E-c)},
\label{eq:neff}
\end{equation}
with $c=1.82$, $1.76$ and $1.72$ at $N=512$, $1024$ and $2048$, fitted on the windows with $\htop\ge0.27$. The windows of the generic routes follow the same curve: for $\htop\ge0.3$ their $n_{\rm eff}$ is between $0.87$ and $1.20$ times the value given by Eq.~(\ref{eq:neff}) at the three values of $N$, and at lower entropy the equation overestimates it, as on the exceptional route. The equation also describes how $n_{\rm eff}$ grows with $N$ in a
given window. At the fat end it is $4.2$, $5.3$ and $7.3$ at $N=512$, $1024$ and $2048$, so that each
doubling of $N$ multiplies it by $1.26$ and $1.37$; since $t_E$ grows by $1/2$ at each doubling, Eq.~(\ref{eq:neff})
predicts a factor $e^{\htop/2}=2^{\htop/(2\ln2)}=1.27$. Since the repeller has about $e^{\htop t}$ periodic orbits of period
up to $t$, Eq.~(\ref{eq:neff}) says that a long-lived resonance is shared by about as many orbits as the repeller has with
period up to $t_E-c$, that is, by the orbits that the dynamics can tell apart in a time somewhat shorter than the Ehrenfest time
\cite{ErmannP3}. This number grows as $N^{\htop/(2\ln2)}$, which is the square root of the number of long-lived
resonances, since the latter grows as $N^{\htop/\ln2}$ according to the fractal Weyl law.

Are these numbers small or large? The random reference of Sec.~\ref{sec:model} answers this. At zero or small entropy
it gives $n_{\rm eff}\simeq1.4$--$2.5$, and its value grows with the entropy, as the spaces of the orbits overlap more,
up to $12.5$, $18.1$ and $26.8$ at the fat end ($N=512$, $1024$, $2048$). A long-lived resonance of
the fat end is therefore concentrated on three to four times fewer orbits than on  random states built from the space spanned by the same scar
functions. The closed map, $w=1$, gives the comparison that the introduction asked for. Its eigenstates are shared by $n_{\rm eff}=9.1$, $13.1$ and $20.0$ orbits at the same values of $N$ (random reference $30$,
$52$ and $92$), against $4.2$, $5.3$ and $7.3$ for the long-lived
resonances of the fat end: two to three times fewer orbits in the open system, and the gap grows with $N$. The opening
removes the orbits that leave the window and the circuits that pass through them, and the long-lived resonances that
remain are concentrated on fewer short periodic orbits than the eigenstates of the closed system.

\begin{figure}
\includegraphics[width=\columnwidth]{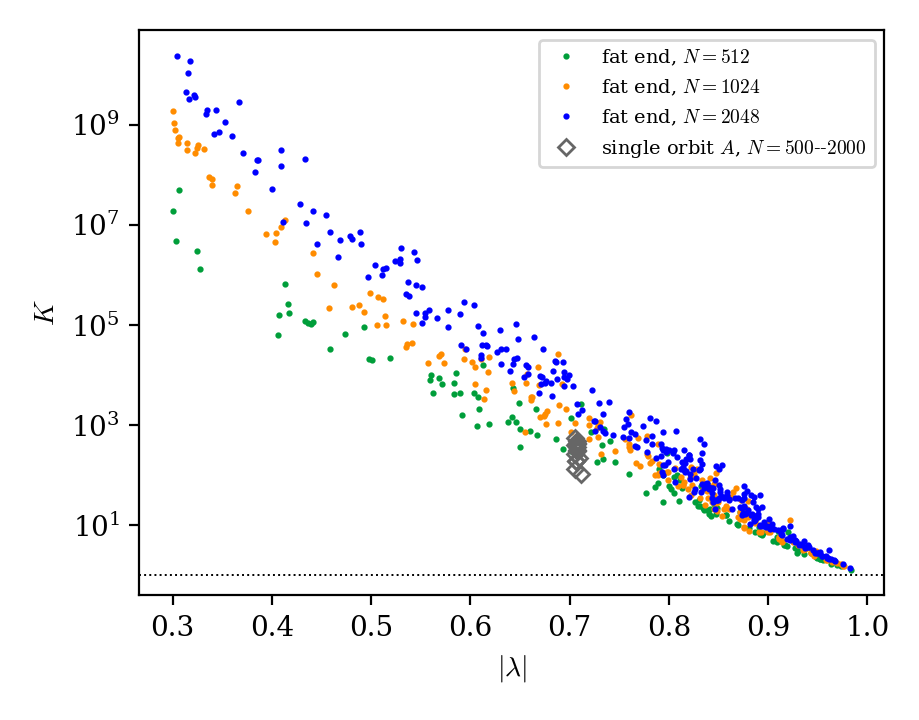}
\caption{Petermann factor $K$, Eq.~(\ref{eq:kappa}), versus $|\lambda|$ for the fat end ($q_c=0.4975$, $w=0.72$) at $N=512$,
$1024$ and $2048$, and for the multiplet of the single orbit $A$ (window $w=1/2$), $N=500$--$2000$. Dotted line: normal
limit $K=1$.}
\label{fig:kappa}
\end{figure}

\paragraph{Non-normality and sensitivity to the edges.} Equation~(\ref{eq:leak}) tells us that the response of a
resonance to a change at the window edge is the product of two different things: its non-normality, $K^{1/2}$, and the
amplitudes of its right and left states at the edge, $a_Ra_L$, which depend on where the edge falls with respect to the
trapped set. Which of the two dominates depends on the repeller. The longest-lived resonances of the fat end are close to
normal (Fig.~\ref{fig:kappa}): for $|\lambda|>0.95$ the median Petermann factor is $1.7$, $1.7$ and $2.2$ at $N=512$,
$1024$ and $2048$, while for $0.75<|\lambda|\le0.95$ it is $17$--$42$. The multiplet of the single orbit $A$, at
$|\lambda|=2^{-1/2}$, has $K$ growing as $N^{1.07}$ and lies at the lower edge of the cloud of the fat end at the same
modulus. Its non-normality amplifies even the small amplitudes that the tails bring to the edges: a ramp of four sites at the edges moves its members in the complex plane by $0.003$, although the points of $A$ lie at a
distance of about $0.08$ in $q$ from the edges. For the nearly normal
resonances of the fat end, instead, the same perturbation matters only when the edge meets the trapped set. Over 25
windows near the fat end ($q_c=0.46$, $0.48$, $0.49$, $0.4975$ and $0.507$, $w=0.69$--$0.75$, $\htop=0.38$--$0.48$), a ramp of four sites moves the 30 longest-lived resonances in the complex plane by a median distance between
$6\times10^{-5}$ and $2\times10^{-2}$, and the
largest shifts occur when a point of a short orbit lies within a site of an edge. This is what happens at the fat end, where the point $6/7$ of the 3-orbit $011$ lies a third of a site inside the right edge, and the median shift is $7\times10^{-3}$. A thin repeller is thus sensitive to the edges through its non-normality, wherever they fall; a fat
repeller is sensitive through the position of the edges with respect to its trapped set.

\section{Conclusions}\label{sec:conc}

We have followed the long-lived resonances of the open quantum baker map, a model of chaotic scattering with a
projective opening, along all the quantum routes to chaos, from a repeller made of one periodic orbit to a fat chaotic
repeller. We asked how they are built from the short periodic orbits and whether each of them keeps the identity of a
single one.

On the generic route, which is what most windows do, the single orbit undergoes a transition to a chaotic repeller when
the window edge reaches a preimage of one of its points, a point that the map sends onto the orbit. From there on, a
cascade of homoclinic loops of the orbit enters the repeller, and the threshold is given by the explicit formula
$w_c=2(q_c-q^*)$, with $q^*$ that preimage. The quantum threshold is as sharp as the lattice allows, and the orbits
outside the window are felt through the tails of the nearest sites. The long-lived spectrum reorganizes strongly in the steps in which the site added to the window meets the classical forward-trapped set, which we can predict from the classical map alone, and hardly elsewhere; the diffractive resonances, instead, move at every step. The multiplet of the single orbit is not
lost at the threshold: its members become two of the longest-lived resonances of the new chaotic set and keep to a large extent
the identity of the orbit. Just above the threshold the young chaotic set has few short orbits, and the protocol of Novaes \textit{et al.}
describes its long-lived resonances with a typical error of a few per cent of their separation. Single-orbit seeds for
the orbits that can be isolated, all but the longest homoclinic loop, reduce the median error by a factor four and the
largest one by a factor seven. Along the route the identity of the short orbits is diluted gradually: each resonance belongs
to one orbit as long as the entropy is zero, it is shared by one to three orbits at low entropy, and for larger entropy
by a number that grows as $e^{\htop(t_E-c)}$. At the fat end a long-lived resonance is shared by two to three times
fewer orbits than an eigenstate of the closed map: the open system keeps the identity of its short orbits better than
the closed one.

The exceptional route, in which the repeller passes through two orbits joined in one direction and a chaotic set that
does not yet contain one of the old orbits, combines in a single stage the minimal elements of the two ends of the
route. As long as the pieces of the repeller are joined in one direction the open map is nearly triangular in their
basis, each piece keeps its own resonances, and the coupling back, which is diffractive, moves them only by amounts of
order $1/N$. There the resonant states of single orbits, computed for each orbit alone and used as seeds of scar
functions, describe the resonances significantly better than Gaussian tubes or than the individual resonances
themselves. Just above its threshold all the orbits of the young chaotic set can be isolated, and single-orbit seeds for all of them lower the median error by a factor $1.7$, and that of the longest-lived
resonances by more than an order of magnitude. When the old orbit finally joins the chaotic set, it does so through the same mechanism as on the generic
route, and its resonance separates again from the others once the homoclinic loops of the orbit have entered. The exceptional case thus completes the picture. The generalized seeds, the resonant states of single orbits, are not
needed at the fat end, where scar functions built on Gaussian tubes for all the short orbits already reproduce the
long-lived resonances with errors below $10^{-4}$, far below their spacing. The role of the generalized seeds is to improve the description of the young chaotic set just above the thresholds of both routes, when its orbits can be isolated, to follow single orbits through the transitions in which they keep or lose their identity, and to incorporate the thin end of the routes into the global semiclassical analysis of how a quantum repeller is built.

\begin{acknowledgments}
Claude (Anthropic) assisted with numerical code, figures and text; the authors directed the work, verified the
results, and are solely responsible for the content.
\end{acknowledgments}

\appendix

\section{The topological pressure}\label{app:pressure}

Let $x$ be a periodic point of period $T$ of the repeller, and $\Lambda_T(x)$ the factor by which the map stretches a
small segment along the unstable direction in the $T$ steps that bring $x$ back to itself. The topological pressure is
\begin{equation}
P(\beta)=\lim_{T\to\infty}\frac1T\ln\sum_{x}\bigl|\Lambda_T(x)\bigr|^{-\beta},
\label{eq:pressure}
\end{equation}
where the sum runs over the periodic points of period $T$ \cite{KantzGrassberger1985,NonnenmacherZworski2009}. For
$\beta=0$ every point counts once and $P(0)=\htop$. For $\beta=1$ every point counts with the inverse of its stretching,
which is the probability that a trajectory started near it stays near it for $T$ steps; the sum is then the
probability of not escaping in $T$ steps, and $P(1)=-\gamma$ is minus the escape rate. For $\beta=1/2$ every point counts
with the square root of that probability. This is the weight of a quantum amplitude, because the probability is the
square of the amplitude: a wave packet that follows a hyperbolic orbit for $T$ steps keeps an amplitude of order
$|\Lambda_T|^{-1/2}$, which is the origin of the modulus $2^{-1/2}=e^{-\lambda_L/2}$ of the multiplet,
Eq.~(\ref{eq:multiplet}). The sum over circuits of the introduction, in which each of the $e^{\htop t}$ circuits of length $t$
carries an amplitude $e^{-\lambda_Lt/2}$, is the sum of Eq.~(\ref{eq:pressure}) at $\beta=1/2$, and it grows or decays as
$e^{P(1/2)t}$. In the baker map every point stretches by $2$ per step, $|\Lambda_T|=2^T$, and
$P(\beta)=\htop-\beta\ln2$.

For smooth open quantum maps Nonnenmacher and Zworski proved that the spectral radius of the open map is at most
$e^{P(1/2)}$, up to corrections that vanish as $N\to\infty$ \cite{NonnenmacherZworski2009}. When $P(1/2)<0$ this means that
all resonances decay at least as fast as $e^{P(1/2)}$ per step: the repeller is too thin to sustain long-lived quantum
states. The classical curve $e^{-\gamma/2}=e^{P(1)/2}$ is, instead, the square root of the classical survival per step,
the decay of an amplitude that follows the classical probability. The baker map is discontinuous and its window is
sharp, so the bound is not established here, and we use $e^{P(1/2)}$ as a reference curve in Figs.~\ref{fig:typical}(a)
and \ref{fig:rare}(a). In all the windows that we computed the leading resonance lies between the two curves. With a single orbit,
$\htop=0$ and $e^{P(1/2)}=2^{-1/2}$, the modulus of the multiplet, which therefore saturates the bound
\cite{ErmannLetter2026}; above the threshold at $q_c=1/2$ the leading resonance lies between $0.93$ and $1.00$ times
$e^{P(1/2)}$ \cite{ErmannP3}.

\section{The family of seeds}\label{app:family}

\begin{table*}
\caption{The family of seeds, Eq.~(\ref{eq:family}), for the orbits $A$ and $C$, $N=2000$, $t_E=5.5$; the quantities are
defined in the text of this appendix. Last row: the exact single-orbit states.}
\label{tab:family}
\begin{ruledtabular}
\begin{tabular}{ccccccccc}
 & \multicolumn{4}{c}{$A$} & \multicolumn{4}{c}{$C$}\\
$m$ & $\varepsilon$ & $K^{-1/2}$ & $\cos\theta_R$ & $\cos\theta_L$ & $\varepsilon$ & $K^{-1/2}$ & $\cos\theta_R$ & $\cos\theta_L$\\
\hline
0 & 0.189 & 1.000 & 0.35 & 0.18 & 0.202 & 1.000 & 0.36 & 0.07\\
1 & 0.018 & 0.686 & 0.50 & 0.25 & 0.033 & 0.692 & 0.51 & 0.10\\
2 & 0.0031 & 0.353 & 0.70 & 0.35 & 0.018 & 0.377 & 0.66 & 0.15\\
3 & 0.0021 & 0.181 & 0.89 & 0.50 & 0.015 & 0.211 & 0.84 & 0.21\\
4 & 0.0014 & 0.102 & 0.986 & 0.70 & 0.0078 & 0.126 & 0.973 & 0.30\\
5 & 0.0003 & 0.067 & 0.999 & 0.89 & 0.0037 & 0.082 & 0.995 & 0.44\\
6 & $<10^{-4}$ & 0.052 & 1.000 & 0.985 & 0.0026 & 0.058 & 0.998 & 0.58\\
8 & $<10^{-4}$ & 0.045 & 1.000 & 1.000 & 0.0008 & 0.039 & 0.999 & 0.74\\
exact & 0 & 0.044 & 1 & 1 & 0 & 0.027 & 1 & 1\\
\end{tabular}
\end{ruledtabular}
\end{table*}

Let $|\alpha_j\rangle$, $j=1,\dots,T$, be the coherent states at the points of an orbit, and $H$ the open map of a window in
which the orbit is alone. The member $m$ of the family of seeds is the set of right and left eigenvectors of the
$T\times T$ matrix of $H$ reduced to the orbit,
\begin{equation}
S_mv=\lambda O_mv,\qquad S_m=L_m^\dagger HR_m,\qquad O_m=L_m^\dagger R_m,
\label{eq:family}
\end{equation}
where the columns of $R_m$ are the states $H^m|\alpha_j\rangle$ and those of $L_m$ the states $(H^\dagger)^m|\alpha_j\rangle$;
the right vectors of the member are $R_mv$ and the left ones $L_mu$, with $u$ the left eigenvectors of
Eq.~(\ref{eq:family}). The evolution only defines the shape of each member, and it stops near the Ehrenfest time; it is not
a way of computing the spectrum, which we always approximate with Eqs.~(\ref{eq:scar}) and (\ref{eq:gep}).
Equation~(\ref{eq:family}) projects the open map on the orbit with the oblique projector $R_mO_m^{-1}L_m^\dagger$. An
oblique projector maps every vector onto a subspace, here the span of $R_m$, along a direction that is not orthogonal to
it, here the complement of the span of $L_m$; it is orthogonal only when the two spans coincide. For $m=0$ they do, the
projector is orthogonal, and we recover the Gaussian tubes, normal by construction, with eigenvalues
$(\cosh\lambda_L)^{-1/2}=0.894$ times the phases of the multiplet \cite{Novaes2009}. For small $m$, where the map is linear
near the orbit, each member is a squeezed tube with widths $2^m\sigma$ and $2^{-m}\sigma$ along the unstable and the stable
manifold, $\sigma=(2\pi N)^{-1/2}$, and the modulus of its eigenvalues is
\begin{equation}
|\lambda_m|=e^{-\lambda_L/2}\Bigl[\frac{1+s^4}{e^{-2\lambda_L}+s^4}\Bigr]^{1/2},\qquad s=2^m,
\label{eq:squeezed}
\end{equation}
the ratio $\langle\psi^L|U|\psi^R\rangle/\langle\psi^L|\psi^R\rangle$ for two Gaussians of widths $s\sigma$ and $\sigma/s$ under
the dilation $q\to2q$: $0.894$, $0.723$ and $0.708$ for $m=0$, $1$ and $2$. Near the Ehrenfest time, $m\simeq t_E=\frac12\log_2N$,
the right states cover the window and are cut by its edges, and the member becomes the single-orbit state.

Table~\ref{tab:family} follows the family for $A$, in its window $w=1/2$, and for $C$, in the window E with a hole at
$q=1/3$. For each member we give the spectral error $\varepsilon$ of its eigenvalues with respect to the exact multiplet;
the normalized overlap $K^{-1/2}=|\langle\psi^L|\psi^R\rangle|/(\|\psi^L\|\|\psi^R\|)$ of its right and left vectors, averaged
over the multiplet, which is one for normal states; and the cosines $\cos\theta_R$ and $\cos\theta_L$ of the largest
principal angles between the space spanned by its right (left) vectors and that spanned by the exact right (left)
single-orbit states, which are one when the two spaces coincide. For both orbits the member $m=0$ is the round tube,
with $K^{-1/2}\simeq1$, and the members move steadily towards the single-orbit state: their eigenvalues reach the multiplet to $10^{-3}$ by $m\simeq5$ for $A$ and by $m\simeq8$ for $C$, their right
spans coincide with the exact one by $m\simeq t_E$, and $K^{-1/2}$ falls towards the values $0.044$ and $0.027$ of the
single-orbit states. The left spans converge more slowly, especially for $C$, whose left states sit on
a few sites. Within each member the right and left vectors of different eigenvalues are orthogonal to machine precision,
a biorthogonality that does not depend on the non-normality. What the non-normality changes is the overlap of the right
and left vectors of the same eigenvalue and the overlap of the right vectors among themselves: for $C$ the latter grows from below $0.01$ for the round tube to $0.34$, close to the value $0.35$ of the exact states,
because all of them lie on the same segments of the unstable manifold, while the left vectors remain nearly orthogonal.

We also asked whether the single-orbit state of $A$ is a combination of scar functions of the other orbits that it
touches along its manifolds. In the window $w=1/2$, $N=1024$, we added to the scar functions of $A$ those of the periodic
orbits of the closed map with a point within $0.03$ of the manifolds of $A$, in order of increasing period, and computed
the weight of each orbit in the approximate resonance from the biorthogonal combination
$p_{\mathcal O}=|\sum_{k\in{\mathcal O}}u_k^*(Ov)_k|$, with $v$ and $u$ the right and left eigenvectors of Eq.~(\ref{eq:gep}), normalized
to $\sum_{\mathcal O} p_{\mathcal O}=1$. With orbits up to period 7 (92 functions in a window of 512 sites) the spanned space contains
$96\,\%$ of the right state, and $A$ keeps $97\,\%$ of the weight. The single-orbit state belongs to its orbit; the other
orbits only dress its shape along the manifolds.

\section{Symbolic dynamics}\label{app:symb}

Every point of the circle has a binary expansion $q=0.a_1a_2a_3\dots$, and the doubling map $q\to2q$ mod 1 shifts it,
$a_1a_2a_3\dots\to a_2a_3\dots$. A periodic orbit corresponds to a periodic sequence, which we write by its repeating
block, its word: $A=01$ is the orbit $\{1/3,2/3\}$, since $1/3=0.\overline{01}$. A preimage of a point $q$ is a point
whose binary expansion is that of $q$ preceded by a finite block of digits; the doubling map sends it onto $q$ after as
many steps as the block has digits. We classify the repeller of a window as follows. We divide the circle into the $2^\mu$
dyadic intervals of length $2^{-\mu}$, keep those contained in the window, and draw an arrow from one interval to another
when the doubling map sends the first onto a set that contains the second. Each set of intervals that can all be reached
from each other by following arrows, a strongly connected component of this graph, is a piece of the repeller. A piece
with as many arrows as intervals is a single periodic orbit; a piece with more arrows than intervals carries positive
entropy. The repeller is transitive when it has a single piece. We keep a window when this classification is the same for
$\mu=12$, $13$ and $14$, and we count the fixed point $q=0$, which appears in the graph twice, as $0.\overline0$ and as
$0.\overline1=1$, only once. The topological entropy is bracketed by the growth rates of the graph built with the
intervals contained in the window and of the graph built with those that meet it; both converge to $\htop$ as $\mu$
grows, and we use $\mu=16$--$20$.

\paragraph{Thresholds.} On the generic routes the orbits that create the entropy are the homoclinic loops $0(01)^n$ of $A$
(or the analogous loops of the period-5 orbit at $q_c=0.40$). Their lowest points are $0.\overline{0(01)^n}$ in binary,
which increase with $n$ towards $0.0\overline{01}=1/6$, the preimage of $1/3$ with the block $0$, so that they enter, as
the window widens, in the order of decreasing $n$, and accumulate at $q^*=1/6$, which gives Eq.~(\ref{eq:wctyp}). On the
exceptional route the new orbits are $(001011)(0011)^n$, with lowest points $0.\overline{001011(0011)^n}$; they increase
with $n$ towards $0.001011\overline{0011}=7/40$, the preimage of $0.\overline{0110}=2/5$ with the block $001$, from
$11/63=0.17460$ for $n=0$ and $0.17498$ for $n=1$.

\paragraph{The staircase of entropies of the exceptional route.} Each orbit of the cascade that enters adds a loop to the
repeller, so the entropy grows by steps; the words $001011$ and $0010110011$ correspond to known plateaus of the entropy of
the doubling map with a hole \cite{Nilsson2010,ErmannP3}. Between the entry of the orbit with $n$ turns and that of the orbit with $n-1$
turns, the repeller is described by sequences made freely of two blocks, $0011$, a turn around $C$, and
$001011(0011)^n$, the leg followed by $n$ turns. The number of such sequences of length $L$ grows as $x^L$, with $x$ the
largest root of
\begin{equation}
x^{-4}+x^{-(6+4n)}=1,
\label{eq:staircase}
\end{equation}
because a sequence of length $L$ ends either with the first block, leaving a sequence of length $L-4$, or with the second
one, leaving a sequence of length $L-6-4n$. The entropy is $\htop=\ln x$. For $n=0$, when the period-6 orbit has entered,
Eq.~(\ref{eq:staircase}) becomes $x^{-4}+x^{-6}=1$, whose largest root is $x=\varrho^{1/2}$, with $\varrho=1.3247$ the real root of
$\varrho^3=\varrho+1$ (known as the plastic number), so that $\htop=\frac12\ln\varrho=0.1406$. The same value comes out of the
graph of dyadic intervals with $\mu=20$, to six significant figures.

\section{The shift of a resonance when one site is added}\label{app:leak}

Let the window have $M$ sites, $H=\Pi_WU\Pi_W$ its open map, and let the next window add the site $n$. In the basis of
the $M$ old sites followed by $n$, the new open map is the bordered matrix
\begin{equation}
H'=\begin{pmatrix}H&|b\rangle\\\langle c|&d\end{pmatrix},
\label{eq:bordered}
\end{equation}
with $|b\rangle=\Pi_WU|n\rangle$, $\langle c|=\langle n|U\Pi_W$ and $d=U_{nn}$.
The vector $|b\rangle$ contains the amplitudes that go in one step from the new site into the window and $\langle c|$ those that
go from the window into the new site. An eigenvector $(|x\rangle,y)$ of $H'$ with eigenvalue $\lambda'$ satisfies
$H|x\rangle+|b\rangle y=\lambda'|x\rangle$ and $\langle c|x\rangle+dy=\lambda'y$. The second equation gives
$y=\langle c|x\rangle/(\lambda'-d)$, the amplitude that the state puts on the new site, and the first one becomes
\begin{equation}
\Bigl[H+\frac{|b\rangle\langle c|}{\lambda'-d}\Bigr]|x\rangle=\lambda'|x\rangle,
\label{eq:schurleak}
\end{equation}
which is exact: adding the site is equivalent to adding to $H$ the operator $|b\rangle\langle c|/(\lambda'-d)$, built from the single pair of vectors $|b\rangle$ and $\langle c|$, which describes going from the window to the new site and coming back in the next step. Its size is the product of the
two amplitudes $|b\rangle$ and $\langle c|$, so it is of second order in the coupling between the window and the new site,
and this is why there is no shift of first order: a resonant state of $H$ has no component on the new site. Treating the
added operator as a small perturbation of $H$, with $\lambda'\simeq\lambda$ in the denominator, the first-order formula
of Sec.~\ref{sec:model} gives
\begin{equation}
\lambda'-\lambda\simeq\frac{\langle\psi^L|b\rangle\langle c|\psi^R\rangle}{(\lambda-d)\langle\psi^L|\psi^R\rangle},
\label{eq:leakapp}
\end{equation}
which is Eq.~(\ref{eq:leak}), since $\langle\psi^L|b\rangle=\langle\psi^L|U|n\rangle$ and $\langle c|\psi^R\rangle=\langle n|U|\psi^R\rangle$
for states that live in the window. Dividing numerator and denominator by $\|\psi^L\|\|\psi^R\|$ and using
Eq.~(\ref{eq:kappa}) gives the product form $a_La_RK^{1/2}/|\lambda-d|$. The approximation holds when the shift is small compared with the distance to the other resonances. For the long-lived
resonances at $N=1024$ the predicted shift is below a third of the local spacing in $73$--$96\,\%$ of the cases, and there
the error of the corrected eigenvalue is, in the median, $4$--$15\,\%$ of the actual shift.

\section{Steps that meet the trapped set}\label{app:steps}

This appendix describes the classical quantity that marks the steps of Figs.~\ref{fig:typical}(b) and \ref{fig:rare}(b).
Let the window have $M$ sites and occupy the arc $W=[a,b)$, with $a$ and $b$ the outer borders of its first and last
cells, and let the next window add the site $n$, whose cell is $c_n=[n/N,(n+1)/N)$, adjacent to one of the edges. The
quantity $a_L$ of Eq.~(\ref{eq:leak}) is the amplitude that goes from the cell $c_n$ into the left state in one step, and
the left state lives on the forward-trapped set of $W$. Its classical counterpart is therefore the probability that a
point of $c_n$ is mapped into $W$ and then stays in $W$. We compute it as follows.
\begin{enumerate}
\item We take $2^{18}$ equally spaced points $q$ in the cell $c_n$.
\item We apply the doubling map $q\to2q$ mod 1 to each point, $T$ times, and keep the points whose images at steps
$1,2,\dots,T$ all lie in $W$; the starting point itself is outside $W$, since the cell is not yet part of the window.
The fraction of points kept is $P_n(T)$.
\item We do the same for $2^{20}$ random points uniformly distributed in $W$, which gives the survival probability
$P_W(T)$ of an average point of the window.
\item The ratio
\begin{equation}
r_n=\frac{P_n(T)}{P_W(T)}
\label{eq:classleak}
\end{equation}
measures how much more (or less) the added cell feeds the trapped set than an average cell of the window.
\end{enumerate}
We take $T=\log_2N$, the time after which the cell has been stretched over the whole circle, so that the survivors are
the points of $c_n$ that lie on the forward-trapped set at the resolution of the lattice. The ratio is converged at this
time: $T=10$ and $T=15$ give the same values at $N=1024$, while $T=5$ still marks cells that only meet points which escape
a few steps later. The ratio is zero when the cell lies in a gap of the forward-trapped set and between $1$ and $30$ when
it meets it; the ticks of Figs.~\ref{fig:typical}(b) and \ref{fig:rare}(b) mark the steps with $r_n>0$. The
corresponding quantum quantity is $Ma_L^2$, averaged over the long-lived resonances, which equals one for a left state
spread uniformly over the window. In the steps with $r_n>0$ the two quantities are correlated, with a Spearman coefficient (Sec.~\ref{sec:typical}) of $0.86$ on the generic route of Sec.~\ref{sec:typical} at $N=1024$.

\section{The reverse coupling between two orbits}\label{app:reverse}

Write the open map in the basis of the single-orbit states of $A$ and $C$ as in Eq.~(\ref{eq:block}), with
$\Lambda_A={\rm diag}(\lambda_k)$ and $\Lambda_C={\rm diag}(\mu_j)$. A resonance $\lambda$ with eigenvector $(a,c)$
satisfies $\Lambda_Aa+V_bc=\lambda a$ and $V_fa+\Lambda_Cc=\lambda c$. The second equation gives $c=(\lambda-\Lambda_C)^{-1}V_fa$,
the part of the eigenvector of $A$ that has followed the heteroclinic orbits to $C$, and the first one becomes
\begin{equation}
\bigl[\Lambda_A+V_b(\lambda-\Lambda_C)^{-1}V_f\bigr]a=\lambda a,
\label{eq:schur}
\end{equation}
which is exact: the block of $C$ has been eliminated (a Schur complement). The second term describes going from $A$ to
$C$ with $V_f$, staying there, and coming back with $V_b$. If $V_b=0$ it vanishes, and the eigenvalues are those of
$\Lambda_A$, whatever $V_f$. For a small $V_b$, the member $\lambda_k$ of the multiplet of $A$ becomes, to lowest order,
\begin{equation}
\lambda\simeq\lambda_k+\sum_j\frac{(V_b)_{kj}(V_f)_{jk}}{\lambda_k-\mu_j},
\label{eq:secondorder}
\end{equation}
a shift of second order in the couplings that contains $V_b$ once. Since $V_f$ is of order one and $V_b$, which comes from
the tails, is of order $1/N$, the shift is of order $1/N$ when $\lambda_k$ is far from every $\mu_j$. When a member of each
multiplet coincide, $\lambda_k\simeq\mu_j$, Eq.~(\ref{eq:secondorder}) breaks down, the two resonances form a $2\times2$
problem with eigenvalues $\lambda_k\pm[(V_b)_{kj}(V_f)_{jk}]^{1/2}$, and they repel by an amount of order $N^{-1/2}$. In the
Walsh quantization $V_b=0$ and the coincident members form a Jordan block, an exceptional point \cite{Heiss2012}.

When do the multiplets coincide? For $A$ the sum in Eq.~(\ref{eq:multiplet}) is $\sum_tb_tp_t=1/3$, and for $C$ it is
$4/5$, so the phases of the two multiplets are $\pi(N/6+k)$ and $\frac{\pi}{2}(2N/5+j)$, with $k=0,1$ and $j=0,\dots,3$.
They are equal modulo $2\pi$ when $j\equiv2k-N/15$ modulo 4, which requires $N/15$ to be an integer; since $N$ is even,
the coincidences occur exactly when $N$ is a multiple of 30. The same argument applies to the old orbit $A$ and the
chaotic set $\mathcal J$ of the exceptional route, with the resonances of $\mathcal J$ in place of the $\mu_j$, as long as no
orbit returns from $\mathcal J$ to $A$.

\bibliography{refs_v9}

\end{document}